\documentclass[11pt]{amsart}
\usepackage{epsfig}
\usepackage{graphicx, subfigure}
\usepackage{amsmath, amssymb,mathabx,mathrsfs}
\usepackage{color}
\usepackage[toc,page]{appendix}
\usepackage{comment}
\usepackage{hyperref}
\usepackage{graphicx}
\usepackage{float}
\usepackage[section]{placeins}

\usepackage{subcaption}
\usepackage{dsfont}

\newtheorem{thm}{Theorem}[section]

\theoremstyle{definition}

\theoremstyle{remark}

\numberwithin{equation}{section}

\newcommand{\R}{\mathbb R}

\newcommand{\N}{\mathbb N}
\newcommand{\eps}{\varepsilon}

\usepackage{xcolor}

\begin{document}
\title[Parameter Selection for Topological Data Analysis] {Parameter Selection for Topological Data Analysis of Financial Market Instabilities}

\author{Gustavo Didier$^*$}
\address{Mathematics Department, Tulane University, USA}
\email{gdidier@tulane.edu}
\author{Marian\ Gidea$^\dag$}
\address{Department of Mathematical Sciences, Yeshiva University, USA}
\email{marian.gidea@yu.edu}
\author{Ruslan Gokhman}
\address{Department of Mathematical Sciences, Yeshiva University, USA}
\email{rgokhman@mail.yu.edu}
\thanks{$^\dag$ Marian  Gidea was partially supported by National Science Foundation (NSF) grant DMS-2307718. $^*$ Gustavo Didier was partially supported by the award NSF DMS 2515732.}

\subjclass[2010]{}

\date{}

\begin{abstract}
We further develop an existing Topological Data Analysis (TDA) method  to detect early warning signals of financial market instabilities in time-series. Specifically, we introduce a new procedure for selecting suitable values for two parameters of the TDA method, namely the time delay used to embed the time series in a high-dimensional space and the size of the sliding window applied to the time series. This procedure is based on time–frequency analysis of the time series via the wavelet transform.
We first use the Log-Periodic Power Law Singularity (LPPLS) model to calibrate the procedure. We then apply it to two financial crashes, namely the S\&P 500 index during  the 2008 market crash and Bitcoin during the 2018 cryptocurrency market crash. For both data sets, the TDA method successfully detects early warning signals of financial instabilities.
\end{abstract}
\maketitle

\section{Introduction}
\label{sec:introduction}

Topological Data Analysis (TDA) is used to describe complex, multi-dimensional data  in terms of  computable topological invariants.
It provides information complementary to that obtained from statistical methods -- rather than fitting a statistical model to the data, TDA directly describes the `shape' of the data. One of the main tools in TDA is persistent homology, which captures, in the aggregate, the number and size of `holes' in a multi-dimensional data set.

In recent years, TDA has been applied to detect critical transitions in financial time series -- abrupt, nonlinear shifts in market dynamics that resemble phase transitions in statistical mechanics and thermodynamics. This perspective treats major market events, such as financial bubbles --  exponentially explosive prices followed by a sudden collapse --   as endogenous phenomena emerging from the system’s  internal dynamics.
For instance, TDA-based methods  have been used to study the 2000 dot-com bubble, the 2008 subprime mortgage crisis, and the 2018 cryptocurrency crash in
\cite{gidea2017topological,gidea2018topological,gidea2020topological,guo2020empirical,katz2021time,rudkin2021uncertainty,akingbade2026null}.
The premise is that, when a system undergoes a critical transition, the shape of the data changes significantly.
These changes are captured quantitatively by spikes in the TDA output signal -- the time series of norms of the persistence landscapes -- that appear prior to the critical transition.

Other applications of TDA  to finance concern identifying anomalies in the association between financial ratios and stock returns \cite{dlotko2021financial}, detecting extreme events in the stock market at continental level \cite{rai2024identifying},  stock selection strategy tailored for sparse portfolio construction \cite{goel2025sparse}, and automatic predictions of ransomware transactions \cite{akcora2020bitcoinheist}.

In  \cite{akingbade2024topological}, a heuristic explanation is provided for why TDA is effective in detecting financial bubbles. It relies on the Log-Periodic Power Law Singularity  (LPPLS) model, which  characterizes  bubbles by super-exponential growth superimposed with oscillations of increasing frequency and decreasing amplitude when approaching a critical time, corresponding to a bubble burst. See  \cite{johansen2000evaluation,sornette2003critical,sornette2017stock}.

The LPPLS model is inspired by statistical physics and is analogous to the Ising model of ferromagnetism. The premise of the LPPLS model is that the market consists of two types of agents: traders with rational expectations and irrational traders who exhibit herding behavior. Analogously to atomic sites in a crystal, where each site can carry either a positive or a negative spin, traders in the LPPLS model can exhibit only two states: buy or sell. Their trading actions result from interactions with other traders as well as from external influences. Through these interactions, the collective behavior of traders can generate global order from local interactions.  When clusters of irrational traders percolate through the market, their collective behavior can drive the system into a bubble regime, analogous to the formation of a percolating cluster in the Ising model. The LPPLS model also incorporates positive feedbacks arising from increasing risk and interactions among agents, so that a bubble can become a self-sustained process. See Section \ref{sec:LPPLS_model} for more details.

The paper  \cite{akingbade2024topological} applies the TDA method to both synthetic LPPLS signals and financial data, and shows the emergence of spikes in the TDA output signal prior to the critical time. The main idea is that the oscillations present in the LPPLS model give rise to `holes' in the point cloud obtained by  embedding  the data in  a high-dimensional space. As the system approaches a critical transition, the number of holes in the point cloud increases, which is captured by the TDA method, and leads to spikes in the TDA output.
However, the method in  \cite{akingbade2024topological} relies on some  ad-hoc choices of the  TDA parameters, particularly  the embedding delay and the sliding-window size (see Sections \ref{sec:embedding} and \ref{sec:windowing}).

In this follow-up paper, we introduce a  method based on the wavelet transform  to systematically select these parameters for any given time series.

As input, we consider a one-dimensional time series $(x_i)_{i=0,\ldots,L-1}$  (for example, a stock price). Using Takens' delay-coordinate embedding with delay $\tau$, we convert it into a $N$-dimensional time series. To this we apply a sliding window of size $w$. Each  window  produces a point cloud of $w$ points in $\mathbb{R}^N$. For each point cloud, we compute persistent homology and evaluate the norm of its persistence landscape. The TDA output consists of the time series of norms of persistence landscapes.

The main observation is that, for an oscillatory signal that exhibits a dominating frequency, in order to capture the topological feature of the signal, the optimal  window size $w$  equals the characteristic period.  The challenge is that, in the LPPLS model the oscillations vary in frequency, hence in  characteristic period.
As the oscillations in the LPPLS model grow in frequency near the critical point, we are interested to capture the transition from low to  high frequencies, and, correspondingly, from long to short characteristic periods.

To identify the relevant  frequencies, we employ the wavelet transform (in several variants), which provides precise localization of dominant frequencies in the time–frequency domain.
Note that, due to the non-stationary nature of the series, standard methods based on the Fourier transform -- including windowed Fourier transform -- were not effective.
On the other hand, methods based on the  wavelet transform -- the discrete wavelet transform, the continuous wavelet transform, and the synchrosqueezed transform -- performed well on both the LPPLS model and real financial data.

Based on these methods, we select window sizes \(w\) within the range of characteristic periods associated with the high-frequency components of the time series. Then, using some results from \cite{perea2015sliding},  we select corresponding delays equal to $\tau=\frac{w}{2N}$.  See also the related paper  \cite{khasawneh2018topological}.

We do not assert that the LPPLS model or the TDA method can account for all financial bubbles.
Indeed, there are other models for financial bubbles, for instance,
rational bubble models \cite{blanchard1982bubbles}, explosive autoregressive models \cite{phillips2011explosive}, and
strict local martingales \cite{jarrow2011detect,Protter2013}.
It is reasonable to assume that different financial bubbles may arise from distinct mechanisms which may require different detection methods.

\section{TDA pipeline}
\label{sec:embedding}
\subsection{Pipeline}
Consider  a  $1$-dimensional time series of length $L$:
\begin{equation}\label{eqn:X}X=\{x_0,x_1,\ldots, x_{L-1} \}.\end{equation}

In order to apply TDA to the time series, we proceed as follows:
\begin{description}
\item[Embedding] transform the $1$-dimensional time series into a multi-dimensional time series with vector values in $\mathbb{R}^N$, by using the delay-coordinate embedding method, with delay $\tau$;
\item[Windowing] apply  a sliding window of size $w$ to the resulting multi-dimensional time series, obtaining a point-cloud in $\mathbb{R}^N$ for each sliding window;
\item[Persistent homology] compute the $d$-dimensional persistence homology (persistence diagrams)  for  each of the point-clouds associated to the sliding windows, for $d=0,1,2,\ldots$;
\item[Vectorization] apply vectorization techniques to embed the persistence diagrams into a Banach space, to obtain a scalar time series of norms of persistence diagrams;
\item[Change point detection] identify changes in the   distribution of the norms, which serve as precursors to financial bubbles.
\end{description}

Implementing the above pipeline requires selecting three  key parameters:
 the embedding dimension $N$, the delay $\tau$, and the size of the sliding window $w$,  which will be explained below.

The dimension $d$ for the persistence homology is a choice of the type of topological features the user wants to observe. More details will be given in Section \ref{sec:persistent}.
In this paper we choose to focus on $1$-dimensional holes, i.e., $d=1$.

We also anticipate that for the selection of the embedding dimension $N$ we will use some standard methods that will be described in Section \ref{sec:embedding}.

Thus, the objective of this paper is to present a method for selecting the parameters  $\tau$ and $w$.

\subsection{Embedding}\label{sec:embedding}
The theoretical foundation for the embedding method is  Takens' embedding theorem, which we now recall.
\begin{thm}[Takens' Theorem] \label{thm:takens} Given
 a compact manifold $\mathcal{M}$ of dimension $D$. For pairs $(\phi, T)$, where $\phi : \mathcal{M} \to \mathbb{R}$ is a $C^2$-function and $T : \mathcal{M} \to \mathcal{M}$ is a $C^2$-diffeomorphism, it is
a generic property -- that is, it holds for a $C^1$ open and dense set of $(\phi, T)$ -- that the delay  map $\Phi_{\phi,T}: M \to\mathbb{R}^N$
given by
\begin{equation}
\label{eqn:Phi} x\mapsto (\phi(x), \phi(T(x)),\ldots,\phi(T^{N-1}(x)))\end{equation}
is an embedding of $\mathcal{M}$ into $\mathbb{R}^N$, provided that $N\ge  2D + 1$.
\end{thm}

The manifold $\mathcal{M}$ here represents the state space of a system, i.e.,  each point $x\in \mathcal{M}$ represents a state.
The function $\phi$ represents an observation (measurement) of the states of the system.
The mapping $T$ defines a  dynamical system on $\mathcal{M}$, i.e., $T(x)$ represents the evolution of an initial state $x$ after $1$ unit of time. Then
$(x,T(x),\ldots,T^{N-1}(x))$ represents an orbit segment of $T$, describing the evolution of the initial state $x$ in $N$ units of time.

The main idea of Takens' theorem  is that the state space $\mathcal{M}$ together with the deterministic evolution law $T$  are viewed as a `black box'. One can only observe the system via successive measurements  $\phi$ of the states of the system over time. The theorem says that one can `reconstruct' the state space via the
 map $\Phi_{\phi,T}$ given by \eqref{eqn:Phi}. For $N\ge 2D+1$, the theorem guarantees that the set of such delay-coordinate vectors constitutes a `copy' of the state space $\mathcal{M}$, and that the mapping
\[(\phi(x),\phi(T(x)),\ldots, \phi(T^{N-1}(x)))\mapsto
(\phi(T(x)),\ldots, \phi(T^{N}(x))) \]
replicates the dynamics of $T$.
In this context, the delay is $\tau=1$, corresponding to observations  made at successive times.

Takens' Theorem has been extended in \cite{sauer1991embedology}  to the case of a compact invariant set (e.g., an
attractor) $\mathcal{A}\subseteq \mathcal{M}$, in which case it is sufficient to consider delay-coordinate vectors
of dimension $N\ge 2D+1$, where $D$ is the box-counting dimension of the invariant
set. For this result, the genericity with respect to $(\phi,T)$ in the statement is replaced by the concept of `prevalence'. The reconstructed set  is topologically equivalent to $\mathcal{A}$.

A stochastic version of Takens' Theorem -- for a deterministic dynamical systems subject to stochastic forcing -- has been developed in \cite{stark2003delay}.

In applications, we are given a finite time series
\[X=\{x_0,x_1,\ldots, x_{L-1}\},\]
consisting  of successive observations of some unknown system. We convert the time series into a sequence of $N$-dimensional  delay-coordinate vectors:

\begin{equation}\begin{split}\label{eqn:z}
    z_0&=(x_0,x_{\tau},\ldots,x_{(N-1) \tau}),\\ z_1&=(x_1,x_{1+\tau},\ldots,x_{1+(N-1)\tau}),\\  &\cdots \\z_{t}&= (x_{t},x_{t+\tau},\ldots,x_{t+(N-1)\tau}),\\ &\cdots \\
    z_{m}&=(x_{L-1-(N-1)\tau},x_{L-1-(N-2)\tau},\ldots,x_{L-1}),\end{split}\end{equation}
where $\tau\ge 1$ is the delay, and $m=(L-1)-(N-1)\tau$ is the length of the $N$-dimensional time series derived from the $1$-dimensional time series $X$.

We need to choose, based solely on the given time series,  the embedding dimension $N$ and the delay $\tau$.

Since the dimension $D$ of the underlying phase space is not known,   the embedding dimensions $N$ has to be selected empirically. A number of ad-hoc methods have been proposed to
estimate whether the image of $\mathcal{M}$ has been fully unfolded within  $\mathbb{R}^N$. For instance, an approach based on nearest neighbors -- whether points that are nearest neighbors in a given embedding dimension remain nearest neighbors in the next higher  dimension -- is provided in \cite{kennel2002false}.

In our applications below, we will only be interested in detecting
$D=1$-dimensional objects (loops surrounding $1$-dimensional holes) in a point cloud, in which case it will be sufficient to select $N\geq 2D+1=3$.

For selecting the appropriate time-delay $\tau$,   methods based  on measuring the autocorrelation or mutual information of the time series have been  described in \cite{fraser1986independent}. Specifically, they choose the delay $\tau$ as the first local minimum of the mutual information between $x_t$ and $x_{t+\tau}$.
The paper \cite{perea2015sliding} studies the embedding of periodic and quasi-periodic signals and determines that the optimal delay $\tau$ is achieved when the embedding is the `roundest'. More precisely, for a periodic signal of period $T$, the optimal delay for an $N$-dimensional embedding is
\begin{equation}\label{eqn:PH}\tau=\frac{T}{2N}.\end{equation}
This delay works well for non-periodic signals, provided that the Fourier spectrum of the signal  has a dominating frequency. In that case, in the above formula $T$ is taken as the characteristic period of the signal, which is  the inverse of the dominant frequency.

An alternative method is proposed in \cite{tsuji2019fast}, where they study the embedding
of general attractors. Their criterion for the optimal delay is to choose the value of $\tau$ that maximizes the width of the hole of the reconstructed attractor. To make this precise, they use persistence homology; see Section \ref{sec:persistent} for details.
A survey of methods for  selecting embedding delays, which also introduces  a new method using persistent homology, can be found in \cite{tan2023selecting}.



\subsection{Windowing}\label{sec:windowing}
Once we have transformed the time series $X$ into a sequence of $N$-dimensional
delay-coordinate vectors as in \eqref{eqn:z}, we apply the windowing method. Specifically, we apply a sliding window of size $w$.
For each positioning of the window  we obtain a point-cloud of size $w$ in $\mathbb{R}^N$:
\begin{equation}\begin{split}\label{eqn:Z}
    Z_0&=(z_0,z_1,\ldots,z_{w-1}),\\
    Z_1&=(z_1,z_2,\ldots,z_{w}),\\
    &\cdots \\
    Z_{t}&= (z_{t},z_{t+1},\ldots,z_{t+w-1}),
    \\ &\cdots \\
    Z_{n}&=(z_{n},z_{n+1},\ldots,z_{n+w-1}),\end{split}\end{equation}
where $n=m-w+1=L-(N-1)\tau-w$, so $n+w-1=m= (L-1)-(N-1)\tau$.


\subsection{Persistent homology}
\label{sec:persistent}

For each point-cloud $Z_t$,  we compute the persistent homology, obtaining the corresponding persistence diagram $P$.

We now briefly recall persistent homology;
for details, see  \cite{edelsbrunner2022computational,carlsson2021topological,postol2023algebraic}.

In general, the input of persistent homology is a  point-cloud   \[Z  = \{z_0, \ldots ,z_{n-1}\}\] embedded in some Euclidean space $\R^N$.

The computation of persistent homology involves a sequence of steps.

We associate to the point cloud $Z$ the  Vietoris-Rips (VR) simplicial complex $R(Z, \eps)$, whose  $k$-simplex are the convex hulls of the sets of vertices $\{z_{i_0},\ldots, z_{i_{k}}\}$ for which the mutual
distance between  any pair of its   vertices is less than~$\eps$.

The VR-simplicial complexes $R(Z, \eps)$ form a filtration with respect to the parameter $\eps$, that is, \[R(Z,\eps)\subseteq
R(Z,\eps')\textrm{ provided } \eps<\eps'.\]

To each complex $R(Z, \eps)$  we associate  its $d$-dimensional homology
$H_d(R(Z,\eps))$ with coefficients in some field, e.g., $\mathbb{Z}_2$.
The generators of the $0$-dimensional homology module $H_0(R(Z,\eps))$  correspond to the
connected components of $R(Z,\eps)$, the generators of the $1$-dimensional homology module  $H_1(R(Z,\eps))$ correspond to   `holes' in $R(Z,\eps)$,  the
generators of the $2$-dimensional homology module  $H_2(R(Z,\eps))$ correspond to  `voids' in $R(Z,\eps)$, etc.
As mentioned earlier,  in this paper we will use only  $1$-dimensional homology.


For each homology generator $\alpha$ that appears in one of the $H_d(R(Z,\eps))$, there is a parameter value $b_\alpha:=\eps_1$, where $\alpha$ appears for the first time  as $\eps$ is increased,  and there is another parameter value  $d_\alpha:=\eps_2$ where $\alpha$ disappears for the first time. The
parameter values $(b_\alpha, d_\alpha)$ represents the `birth' and `death' of $\alpha$. The multiplicity
$\mu_\alpha(b_\alpha,d_\alpha)$ of the point $(b_\alpha,d_\alpha)$ equals the number of generators $\alpha$ that are born at ${b_\alpha}$ and die at ${d_\alpha}$.
This multiplicity is finite since the simplicial complex is finite.
The difference \[\textrm{pers}(\alpha)=d_\alpha-b_\alpha\] between the death and the birth of $\alpha$ is referred to as the persistence of the homology generator.

The information on  the $d$-dimensional homology generators at all resolution levels can be encoded in a \emph{persistence diagram}
$P_d$, consisting of the the points  $p_\alpha=p_\alpha(b_\alpha,d_\alpha)\in\mathbb{R}^2$, together with their
    multiplicity $\mu_\alpha=\mu_\alpha(b_\alpha,d_\alpha)$, as well as all points on the positive diagonal  of $\mathbb{R}^2$.
The axes of a persistence diagram are birth values on the horizontal axis and death values on the vertical axis.

\subsection{Vectorization}

For each point-cloud $Z_t$ in \eqref{eqn:z},  we compute the persistent homology, obtaining the corresponding persistence diagram $P_{t,d}$. We then vectorize the persistence diagrams, converting them into \emph{persistence landscapes}. For details, see \cite{bubenik2015statistical,bubenik2017persistence}.

 In general, given a persistence diagram $P_d$, the corresponding persistence landscape is a  sequences of functions in the  Banach space $L^p(\N\times \R)$, with $p\geq 1$, defined as follows.
To each birth-death point $(b_\alpha,d_\alpha) \in P_d$, we associate a piecewise linear function
\begin{equation}\label{eqn:landscape_1}
L_{(b_\alpha,d_\alpha)}(x)=\left\{
                          \begin{array}{ll}
                            x-b_\alpha, & \hbox{if $x\in\left(b_\alpha,\frac{b_\alpha+d_\alpha}{2}\right]$;} \\
                            -x+d_\alpha, & \hbox{if $x\in\left(\frac{b_\alpha+d_\alpha}{2},d_\alpha\right)$;} \\
                            0, & \hbox{if $x\not\in (b_\alpha, d_\alpha)$.}
                          \end{array}
                        \right.
\end{equation}
Then, to  the whole persistence diagram $P_d$  we associate the sequence of functions
$\lambda_{d}=(\lambda_{d,i})_{i\in\mathbb{N}}$, where
$\lambda_{d,i}:\mathbb{R}\to[0,+\infty]$ is
given by
\begin{equation}\label{eqn:landscape_2} \lambda_{d,i}(x)=i\textrm{-max}\{L_{(b_\alpha,d_\alpha)}(x)\,|\, (b_\alpha,d_\alpha)\in P_d\},
\end{equation}
where  $i\textrm{-max}$ denotes the $i$-th largest value of a  function.
We set $\lambda_{d,i}(x) = 0$ if
the $i$-th largest value does not exist.

We define the $L^p$ norm of $\lambda_{i}$   by
\begin{equation}\label{eqn:landscape_3}\|\lambda_{d,i}\|_p=\left (\sum_{i=1}^{\infty}\|\lambda_{d,i}\|_p^p\right)^{1/p},\end{equation}
where  $\|\cdot\|_p$ denotes the $L^p$-norm of a function with respect to  the Lebesgue measure on $\R$.
The persistence landscapes form a subset of the Banach space $L^p(\N\times \R)$.



\subsection{Change point detection}
\label{sec:CPD}
The sequence of persistence diagrams $P_{t,d}$ yields a sequence of persistence landscapes $ \lambda_{t,d} $.
Taking the $\|\cdot\|_p$-norms yields the time series $\|\lambda_{t,d}\|_p$.
We  look for spikes in this time series.
Previous works \cite{gidea2017topological,gidea2018topological,gidea2020topological} suggest that such spikes appear in the time series of norms of the persistence landscapes prior to a critical transition.
To identify spikes in the time series, we use change point detection methods. See \cite{truong2020selective} for a survey,

Change point detection applies  a sliding window along  the given signal.
For each index $t$, one uses some algorithm to measure   the discrepancy between the  `left sub-window' and the  `right sub-window', via some  cost function.
Once the complete discrepancy along the signal has been computed, a peak search procedure is performed to find change points.

\section{LPPLS model}
\label{sec:LPPLS_model}
The Log-Periodic Power Law Singularity (LPPLS) model has been proposed as a framework for modeling financial bubbles. Some relevant papers include \cite{sornette1996stock, johansen1996discrete, feigenbaum1996discrete, johansen1999critical, johansen1999modeling, johansen1999predicting, johansen2000crashes, yan2012detection, lin2013diagnostics, seyrich2016micro, sornette2017stock}.
The model describes the behavior of a system as it approaches a singularity (like a bubble burst) by combining a power-law component with log-periodic oscillations.  Some heuristics of the model were presented in Section \ref{sec:introduction}.

The model equation depends on several non-linear parameters -- the critical time $t_c$ (when the singularity is expected), the power-law exponent $m$, and the frequency of oscillations $w$ -- as well as  some linear parameters -- $A$, $B$, and $C$, which scale the power-law and oscillatory components.
The model asserts that the price of an asset approaching a critical transition follows a stochastic process whose expectation of the logarithm satisfies
\begin{equation}
\begin{split}
E[\ln p(t)]=&A+B(t_c-t)^m+C(t_c-t)^m\cos(\omega\ln (t_c-t)-\phi)\\
=&A+B(t_c-t)^m+C_1(t_c-t)^m\cos(\omega\ln (t_c-t))\\&\qquad \qquad\qquad\,\,\,+C_2(t_c-t)^m\sin(\omega\ln (t_c-t)),
\end{split}
\label{eqn:LPPLS_expected}
\end{equation}
where $C=\sqrt{C_1^2+C_2^2}$.

The function in \eqref{eqn:LPPLS_expected} has a singularity at  $t=t_c$ which corresponds to the time of the crash.

The model parameters $A,B,C,m,\phi,t_c$  are required to satisfy the following ad-hoc conditions  $A>0$, $B<0$ (for positive bubbles), $C>0$,  $0<m<1$. Also $t_c$ is required to occur after the last data point in the time series but within   a short interval after the end of the fitting window -- typically no more than a fraction (e.g., 25\%) of the total length of the time series used for fitting.  If the model that best fits the  data fails to satisfy these conditions, it is discarded.

Some neural network based methods to fit the LPPLS model to data were developed in \cite{nielsen2024deep,BiyyalaGidea2025}

The paper \cite{akingbade2024topological} uses the LPPLS model to justify why TDA method is effective at detecting  financial bubbles.
It shows that when the LPPLS model fits a financial dataset for a financial bubble, the norms of the persistence landscapes exhibit spikes prior to the critical time
$t_c$. While the paper emphasizes the importance of the window size
$w$ and the delay $\tau$ in the analysis, it ends up selecting  $w$  and $\tau$ through an ad-hoc procedure.
The main observation is that larger values of $w $ better capture  low-frequency oscillations, and the smaller values of $w$ better capture high-frequency oscillations. Also, larger values of $\tau$ produce stronger TDA signal compared to smaller values.

\section{Selection of the window size via wavelet transforms}
\label{sec:wavelet}
In this section, we briefly review time-frequency analysis with a view towards introducing the wavelet transform (cf.\ \cite{daubechies1992ten,mallat:2009}). Then, we describe a procedure to apply wavelets in the analysis of time series with the purpose of finding optimal values for the sliding window size $w$ in \eqref{eqn:z}.


\subsection{Context: time-frequency resolution}

A \textit{time-frequency dictionary} ${\mathcal D} = \{\phi_{\lambda}\}_{\lambda \in \Lambda}$ is a family of unit-norm functions $\phi_{\lambda}$ -- also called ``atoms" --  based on which one constructs representations of a signal. For example, if ${\mathcal D}$ is a countable orthonormal basis of $\mathbb{L}^2(\mathbb{R})$, we can write
\[\mathbb{L}^2(\mathbb{R}) \ni x(t) = \sum_{n} \langle x, \phi_n \rangle \hspace{0.5mm}\phi_n(t).\]

As an example, the classical sinusoidal functions $\{e^{\mathbf{i} \omega t}\}_{\omega \in \mathbb{R}}$ are perfectly localized in the Fourier domain, namely, they exhibit point masses on each characteristic frequency $\omega$. Hence, the dictionary (orthonormal basis)
\begin{equation}\label{e:exp(int)}
\{e^{\mathbf{i} n t}\}_{n \in \mathbb{Z}}
\end{equation}
naturally leads to parsimonious representations $x(t) = \sum_{n} \langle x, e^{\mathbf{i} n \cdot} \rangle \hspace{0.5mm}e^{\mathbf{i} n t}$ of signals $x \in \mathbb {L}^2[0,2\pi]$, where the coefficients $\langle x, e^{\mathbf{i} n \cdot} \rangle$  are the \textit{Fourier transform} (FT).

Nevertheless, the functions \eqref{e:exp(int)} are poorly localized in time -- in fact, their support is the entire interval. This feature of the orthonormal basis \eqref{e:exp(int)} is a major drawback in the analysis of signals exhibiting time-varying frequencies ~\cite{gabor:1946}.
For this reason, in applied harmonic analysis it is often desirable to pick atoms $\phi_\lambda$ that are well-localized in the time-frequency plane~\cite{flandrin:1998}.


So, let $\phi_\lambda$ be an atom, and let
$$
\sigma^2_{u,\lambda} := \int_{\mathbb{R}} |t-u|^2 \big| \phi_{\lambda}(t)\big|^2 dt, \quad
\sigma^2_{\xi,\lambda} := \frac{1}{2 \pi} \int_{\mathbb{R}} |\omega- \xi|^2 \big| \widehat{\phi}_{\lambda}(\omega)\big|^2 d \omega, \quad
$$
be its time- and frequency-domain ``variances" around the time and frequency points $u:= \int_{\mathbb{R}} t \hspace{0.5mm}\big| \phi_{\lambda}(t)\big|^2 dt$ and $\xi:= \frac{1}{2\pi} \int_{\mathbb{R}} \omega \hspace{0.5mm} \big|\widehat{\phi}_{\lambda}(\omega) \big|^2 d \omega$, respectively. A \textit{Heisenberg box} is a rectangle centered at $(u,\xi)$ and with sides of length $\sigma_{u,\lambda}$ and $\sigma_{\xi,\lambda}$. These rectangles provide a visually appealling measure of time-frequency resolution, where $\sigma_{u,\lambda} \cdot\sigma_{\xi,\lambda} \geq \frac{1}{2}$ as a consequence of Heisenberg's uncertainty principle.

\subsection{Windowed Fourier transforms}  A \textit{windowed Fourier dictionary} provides a framework for the analysis of time-varying frequencies in the following way. First, pick a unit-norm, zero-mean time window such as the Gaussian window function
$$
g(t) = (\pi \sigma^2)^{-1/4}e^{- t^2/(2\sigma^2)}, \quad \sigma > 0.
$$
Then, construct a dictionary by translating $g$ in both time and frequency, i.e.,
\begin{equation}\label{e:dictionary_windowedFT}
{\mathcal D} = \{g_{u,\omega}(t) = g(t-u) e^{\mathbf{i} \omega t}\}_{(u,\omega) \in \mathbb{R}^2}.
\end{equation}
The associated \textit{windowed Fourier transform} (WFT) $\langle x, g_{u,\omega} \rangle$ projects each signal on the dictionary atoms. Note that, as desired, the WFT can be interpreted as a FT of $x$ at the frequency $\omega$, localized by the window $g(t - u)$ in the neighborhood of the time point $u$.




As it turns out, it can be shown that the waveforms involved in \eqref{e:dictionary_windowedFT} have \textit{fixed} time and frequency resolution as measured by the sides of its Heisenberg boxes (\cite{mallat:2009}, Chapter 4). By contrast, structures with distinct time-frequency resolutions may coexist in recorded signals from many areas such as geophysics or neuroscience. Namely, some signal features may be sharply localized in time, whereas others may be sharply localized in frequency. This type of signal calls for tools whose time and frequency resolutions are adaptive -- this is what wavelet analysis provides.





\subsection{Continuous wavelet transform} 




A \textit{wavelet} is a prototypical wave-like function that is orthogonal to polynomials. Unlike the WFT, the associated wavelet transform provides good time and frequency resolutions for high- and low-frequency events, respectively -- the combination best suited for many real signals. In addition, unlike the Fourier transform -- which draws upon a fixed trigonometric basis -- the wavelet transform allows for the selection of a wavelet from a broad functional family, depending on the features of the original signal and of the type of information to be extracted. Lossless decompositions of a broad class of signals can be obtained by combining projections of the signal on scaled and translated versions of a wavelet and of its low-frequency companion, called a \textit{scaling function}. Hereinafter, we provide more details.\\

A \textit{(mother) wavelet} is a real or complex-valued function $\psi$ satisfying the following properties.
\begin{itemize}
\item [$(i)$] It has unit norm (energy), i.e., 
\[\int_{-\infty}^{+\infty} |\psi(t)|^2 dt = 1;\]
\item [$(ii)$] It has $N_{\psi} \in \mathbb{N} \cup \{\infty\}$ \textit{vanishing moments}, i.e.,
$$
\int^{+ \infty}_{- \infty} t^{\ell} \psi(t) dt = 0, \quad \ell = 0,1,\hdots, N_{\psi}-1, \quad \textnormal{and}\quad
\int^{+ \infty}_{- \infty} t^{N_{\psi}} \psi(t) dt \neq 0.
$$
\end{itemize}
Depending on the goals of the study, one may pick a wavelet that satisfies some additional mathematical properties (e.g., smoothness, compact support, etc.).
\\ 

\noindent \textbf{Examples}. Historically, the narrative of wavelet analysis started with the definition of the \textit{Haar wavelet}~\cite{haar:1910}, which is given by $\psi(t) = \mathds{1}_{[0,1/2)}(t) - \mathds{1}_{[1/2,1]}(t) $. The Haar wavelet is compactly supported and discontinuous (and, hence, has slow Fourier domain decay). Since it has only $N_{\psi} = 1$ vanishing moment, it is ill-adapted to approximating smooth functions.

The \textit{Shannon wavelet} is defined in the Fourier domain as
$$\widehat{\psi}(\omega) = e^{- \mathbf{i}\omega/2} \mathds{1}_{[\pi,2 \pi]}(|\omega|).
$$
From its expression we can see that it plays the role of a high-pass filter when convolved with a signal. Furthermore, in the time domain, we can write
$$
\psi(t) = \frac{\sin\big(2\pi(t-1/2)\big)}{2\pi(t-1/2)}
- \frac{\sin\big(\pi(t-1/2)\big)}{\pi(t-1/2)}.
$$
Hence, $\psi \in \mathbb{C}^{\infty}(\mathbb{R})$, but it has slow asymptotic decay. It can further be shown that $N_{\psi} = \infty$.

\begin{figure}
$\begin{array}{cc}
 \includegraphics[width=0.5\linewidth]{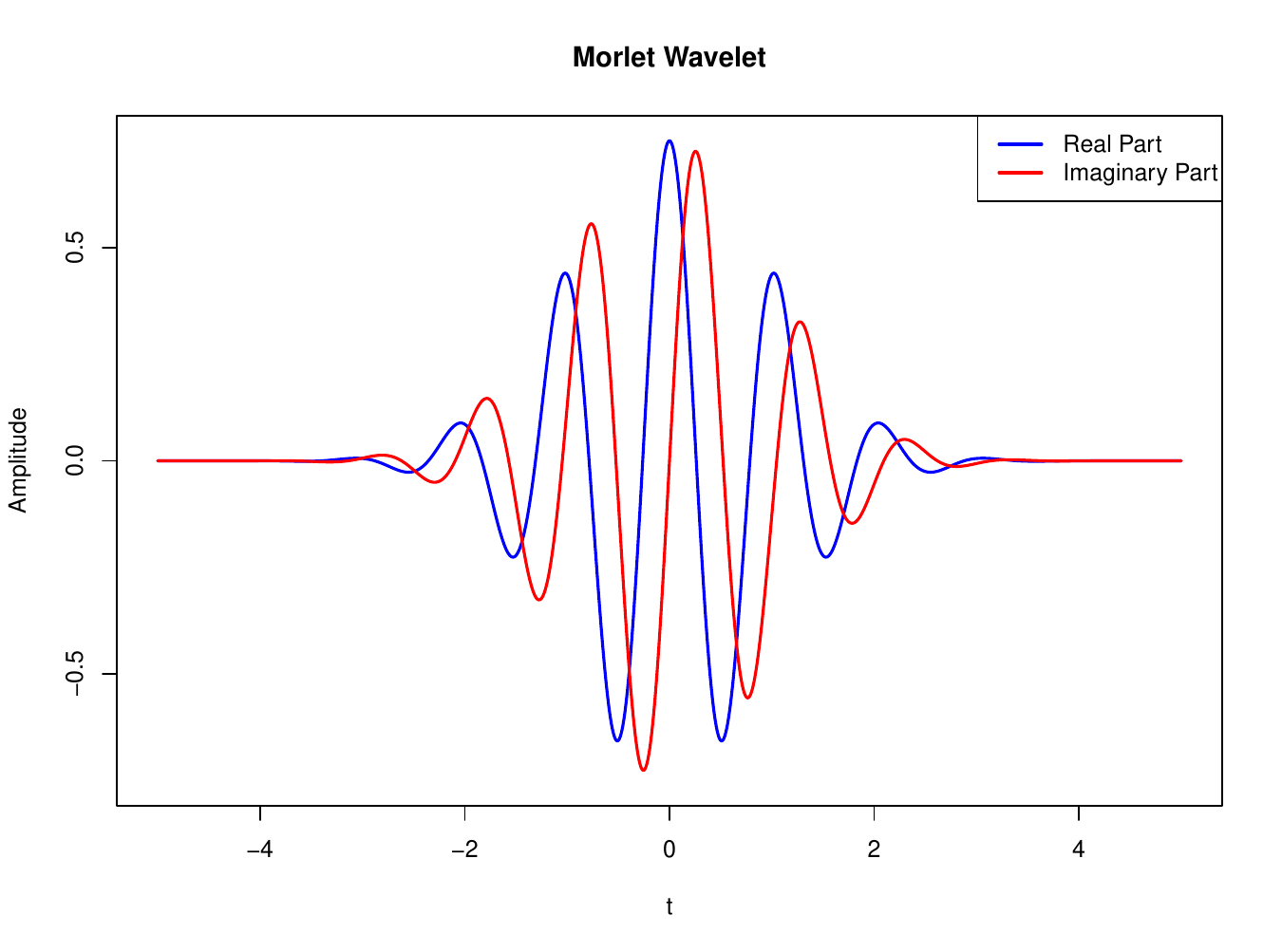} & \includegraphics[width=0.5\linewidth]{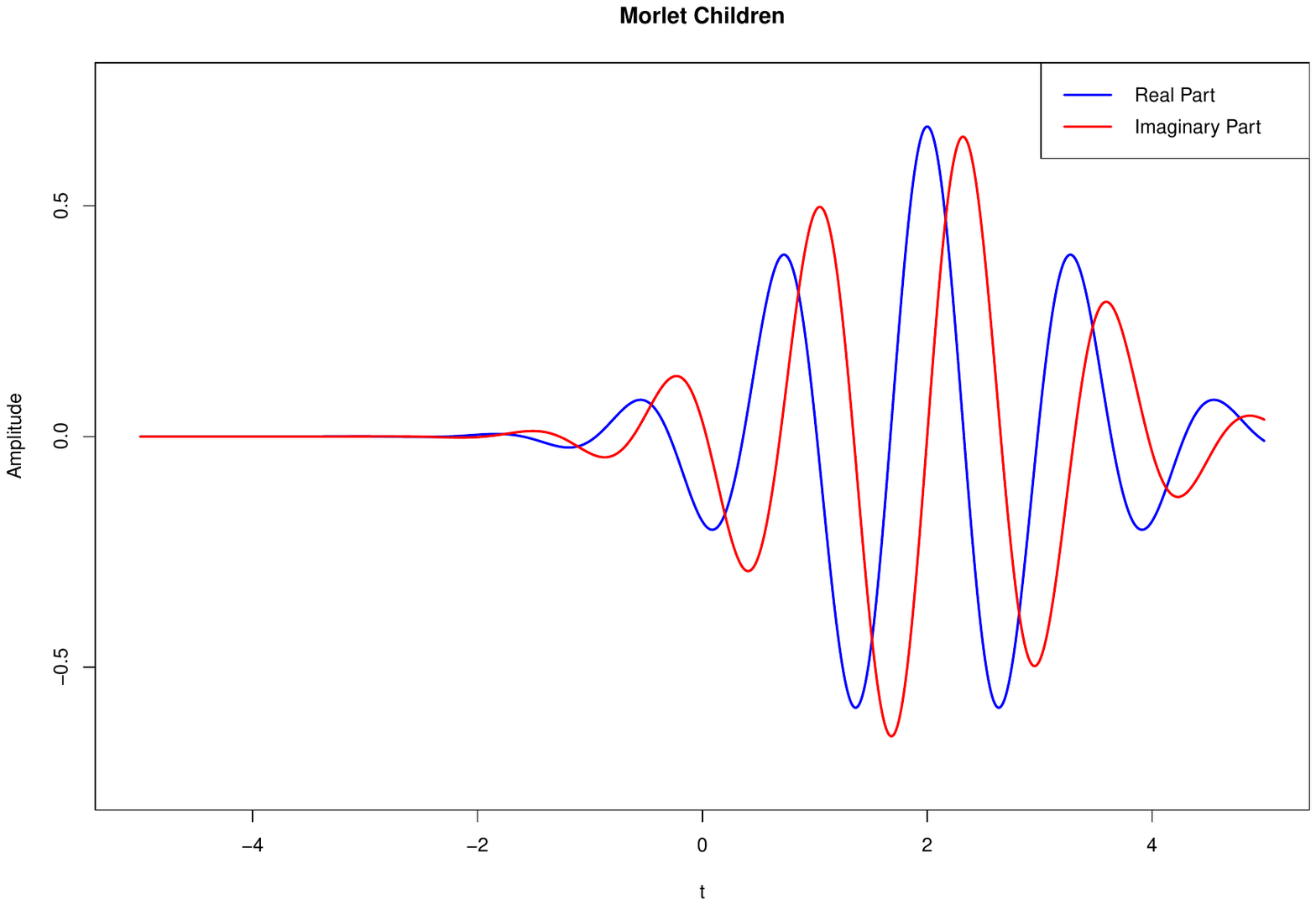}\\
  \includegraphics[width=0.5\linewidth]{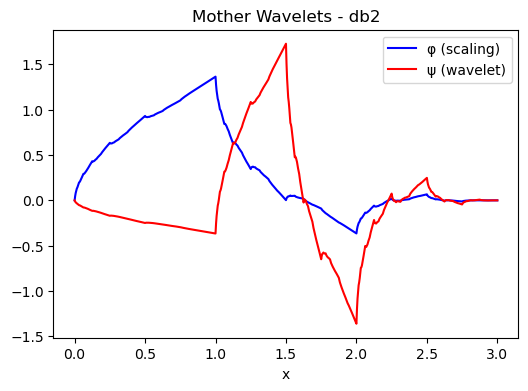} & \includegraphics[width=0.5\linewidth]{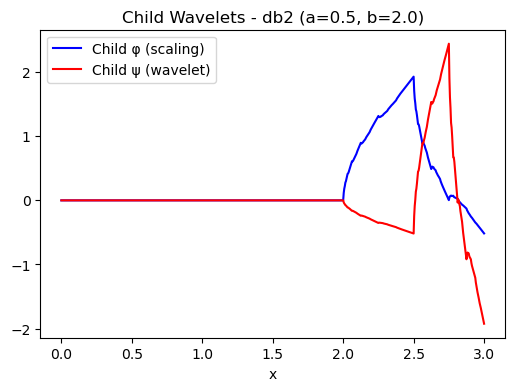}
\end{array}$
\caption{Top left: {complex Morlet} mother wavelet. Top right: Morlet  child wavelet. Bottom left:  Daubechies mother wavelet with $N_{\psi} = 2$ vanishing moments. Bottom right:  Daubechies child wavelet. }
\label{fig:Morlet}
\end{figure}

{The \textit{complex Morlet wavelet} is defined as
\begin{equation}\label{e:Morlet}
\psi(t) = C_{\psi} e^{- \frac{t^2}{2 \sigma^2}} \Big( e^{i \omega_0 t} - e^{- \frac{\sigma^2 \omega^2_0}{2} } \Big) \approx g(t)\hspace{0.5mm} e^{i \omega_0 t},
\end{equation}
where $C_{\psi} > 0$ is a normalization constant and $g(t) := \frac{1}{(\sigma^2 \pi)^{1/4}} \exp\Big\{ - \frac{t^2}{2 \sigma^2} \Big\}$ (see Fig.~\ref{fig:Morlet}). The bandwidth parameter $\sigma^2 >0 $ controls how localized the wavelet is in the Fourier domain. Higher values of $\sigma^2$ correspond to better frequency localization, but poorer time localization. The parameter $\omega_0 >0$ sets the central angular frequency. The approximation in \eqref{e:Morlet} is accurate when $\sigma \cdot \omega_0$ is large. In this case, we can simply write
$$
\widehat{\psi}(\omega) \approx \widehat{g}(\omega - \omega_0)
$$
(see \cite{mallat:2009}). In all computational and data analysis work done in this paper, we use the complex Morlet wavelet with $\sigma^2=1$ and $\omega_0 = 6$.}\\ 



Scaling the mother wavelet $\psi$ by $s >0 $ and translating by the time shift $u \in \mathbb{R}$ give rise to the \emph{children wavelets}
\begin{equation}\label{e:rescaled_shifted_psi}
\psi_{s,u}(t) = \frac{1}{\sqrt{s}}\psi\left ( \frac{t-u}{s}\right ), \quad s > 0, \quad u \in \mathbb{R}.
\end{equation}
An example of a ``child" (complex Morlet) wavelet is shown in Fig.~\ref{fig:Morlet}. Starting from \eqref{e:rescaled_shifted_psi}, the Continuous Wavelet Transform (CWT) of a function $x(t)\in L^2(\mathbb{R})$ is defined as the inner-product
\begin{equation}\label{e:CWT}
W_x(s,u)=\int_{-\infty}^{+\infty} x(t)\bar{\psi}_{s,u} (t) dt,
\end{equation}
where $\bar{\cdot}$ denotes the complex conjugate. The two parameters of the CWT in \eqref{e:CWT} --  the time translation \(u\) and the scale \(s\), the latter being inversely related to the frequency -- make it possible to gather signal information simultaneously from the time and frequency domains.

If, in addition, the wavelet satisfies the admissibility condition
\[C_\psi=\int_{-\infty}^{+\infty} \frac{|\hat{\psi}(\omega)|^2}{|\omega|}d\omega<+\infty,\]
then for any real-valued $f \in \mathbb{L}^2(\mathbb{R})$ we obtain a decomposition
\begin{equation}\label{e:f(t)=CWT}
x(t) = \frac{1}{C_\psi} \int^{+ \infty}_0 \int^{+\infty}_{-\infty} W_x(u,s) \frac{1}{\sqrt{s}} \psi\Big(\frac{t-u}{s} \Big) du \frac{ds}{s^2}
\end{equation}
(\cite{mallat:2009}, Theorem 4.4). The associated dictionary is given by
\begin{equation}\label{e:CWT_dictionary}
{\mathcal D}= \Big\{ \psi_{s,u}(t) = \frac{1}{\sqrt{s}} \psi\Big( \frac{t-u}{s}\Big)\Big\}_{u \in \mathbb{R}, \hspace{0.5mm}s > 0}.
\end{equation}
As a consequence of \eqref{e:f(t)=CWT}, the class \eqref{e:CWT_dictionary} represents one-dimensional signals by means of (highly redundant) time-scale coefficients \eqref{e:CWT} as a function of $(u,s)$.

A useful tool for visualizing significant scales (or frequencies) of a signal is the \emph{scaleogram}, which gives the amplitude of $W_x(s,u)$, i.e.,
\[ | W_x(s,u) | . \]
The visual representation of the scaleogram is a 2D-heat map depicting  the energy $| W_x(s,u) |$ of the wavelet transform. It shows how the energy of different frequency components of a signal changes over time.
The horizontal axis of the scaleogram represents time (the translation parameter $u$)
and the vertical axis the scale $s$ (inverse proportional to frequency).
The color intensity at each point $(s,u)$ represents the energy of wavelet coefficients $| W_x(s,u) |$.
The scaleogram shows where and when different frequency components occur in the signal. {For examples of CWT scaleograms based on the complex Morlet wavelet, see Figs.~\ref{fig:DWT_simplified_LPPLS}, \ref{fig:DWT_LPPLS} and \ref{fig:DWT_noisy_LPPLS}.}

\subsection{Discrete wavelet transform}

One strong reason for the interest in developing orthonormal bases of time-frequency atoms is that they remove all redundancy from a dictionary and further provide numerically stable representations of signals.

So, given a wavelet $\psi$, a \textit{wavelet orthonormal basis}
\begin{equation}\label{e:wavelet_ortho_basis}
\Big\{ \psi_{j,n}(t) := \frac{1}{2^{j/2}} \psi\Big( \frac{t - 2^jn}{2^j}\Big) \Big\}_{(j,n) \in \mathbb{Z}^2}
\end{equation}
of $\mathbb{L}^2(\mathbb{R})$ is an example of a time-frequency basis obtained by rescaling $\psi$ by means of a dyadic factor $s = 2^j$ and next translating it by $2^j n$. In the time-frequency plane, the Heisenberg box for the (``child") wavelet function $\psi_{j,n}$ is obtained by dilating and translating the Heisenberg box of the original wavelet $\psi$ by factors of $2^j$ and $2^j n$, respectively. Consequently, a wavelet orthonormal basis \eqref{e:wavelet_ortho_basis} is a subdictionary of the continuous wavelet transform dictionary \eqref{e:CWT_dictionary}, and yields a perfect tiling of the time-frequency plane. As a result, for any $x \in \mathbb{L}^2(\mathbb{R})$, we can write
\begin{equation}\label{e:f=sum_sum_psi-j,n}
x(t) = \sum^{+\infty}_{j = - \infty}\sum^{+\infty}_{n = - \infty}\langle x, \psi_{j,n}\rangle\hspace{1mm} \psi_{j,n}(t),
\end{equation}
where the coefficient $\langle x, \psi_{j,n}\rangle = \int 2^{-j/2} \psi(2^{-j}t - n) x(t) dt$ is called the \textit{discrete wavelet transform} (DWT) of $x$ at $(j,n)$.


It is very useful to further introduce the notion of \textit{multiresolution approximation} ~\cite{mallat:1989,meyer:1992}, i.e., a sequence of nested subspaces ${\mathbf V}_j \subseteq {\mathbf V}_{j-1} \subseteq \hdots \subseteq \mathbb{L}^2(\mathbb{R})$, where
\begin{equation}\label{e:V_j-1=V_j+W_j}
{\mathbf V}_{j-1} = {\mathbf V}_{j} \oplus {\mathbf W}_{j}, \quad j \in \mathbb{Z}.
\end{equation}
In \eqref{e:V_j-1=V_j+W_j}, the subspace ${\mathbf W}_{j}$ is generated by $\{\psi_{j,n}\}_{n \in \mathbb{Z}}$. In turn, ${\mathbf V}_{j}$ is generated by the functions $\Big\{\phi_{j,n}(t) := \frac{1}{2^{j/2}} \phi\Big( \frac{t - 2^jn}{2^j}\Big)\Big\}_{n \in \mathbb{Z}}$, where $\phi \in \mathbb{L}^2(\mathbb{R})$ is called a \textit{scaling function}. As a consequence, we can truncate the sum in $j$ in \eqref{e:f=sum_sum_psi-j,n} and write, for any $J \in \mathbb{Z}$,
\begin{equation}\label{e:sum_phi_+_sum_sum_psi}
x(t) = \sum^{+\infty}_{n = - \infty}\langle x, \phi_{J,n}\rangle\hspace{1mm} \phi_{J,n}(t) + \sum^{J}_{j = - \infty}\sum^{+\infty}_{n = - \infty}\langle x, \psi_{j,n}\rangle\hspace{1mm} \psi_{j,n}(t).
\end{equation}
In \eqref{e:sum_phi_+_sum_sum_psi}, for each $j$,
\begin{equation}\label{e:a-j,n_d-j,n}
a_{j,n}:= \langle x, \phi_{j,n}\rangle \quad \textnormal{and}  \quad d_{j,n}:=\langle x, \psi_{j,n}\rangle
\end{equation}
are called \textit{approximation} and \textit{detail} coefficients, respectively. They encapsulate the large-scale (low-frequency) and small-scale (high-frequency) information, respectively, carried by the signal $x$.

The expression \eqref{e:sum_phi_+_sum_sum_psi} allows us to describe a striking connection between harmonic analysis and discrete signal processing. \textit{Mallat's fast wavelet transform (FWT) algorithm} is a pyramidal computational scheme for calculating the approximations and detail coefficients across different scales. More specifically, from the so-named \textit{decomposition} standpoint, for each $j$ the algorithm decomposes an approximation sequence $\{a_{j,n}\}_{n \in \mathbb{Z}}$ into the sequences of approximation and detail coefficients \eqref{e:a-j,n_d-j,n} at the next coarser scale $j +1$ by means of a filtering procedure. This procedure consists in applying the so-called low-pass and high-pass \textit{conjugate mirror filters} (CMFs)~\cite{mallat:2009}, followed by dyadic downsampling. From the so-named \textit{reconstruction} standpoint, the process is reversed: for each $j$, the algorithm uses upsampling and CMF filtering to combine approximation and detail sequences \eqref{e:a-j,n_d-j,n} at scale $j$ to obtain the approximation sequence at the next finer scale $j-1$. It can be shown that the FWT has linear complexity, ${\mathcal O}(n)$, which is faster than the fast Fourier transform. Remarkably, the FWT does not require explicit knowledge of the scaling and wavelet functions. \\

\noindent \textbf{Example}.  The accuracy and practical efficiency of the FWT is greatly enhanced when the CMFs have \textit{finite} length. For any number of vanishing moments $N_{\psi} \in \mathbb{N}$, Daubechies' seminal contribution~\cite{daubechies:1988} was to use finite CMFs to construct families of wavelets with compact time domain support of minimum length $2 N_{\psi}-1$. Haar and Shannon wavelets can be interpreted as Daubechies wavelets having, respectively, $N_{\psi} = 1$ and $N_{\psi} = \infty$ vanishing moments. In general, the Daubechies wavelets are not available in closed form -- nevertheless, as explained, this is not an issue in the framework of the FWT algorithm. {For the sake of illustration, the Daubechies wavelet is displayed in Fig.~\ref{fig:Morlet}.}

{See Figs.~\ref{fig:DWT_simplified_LPPLS}, \ref{fig:DWT_LPPLS} and \ref{fig:DWT_noisy_LPPLS} for examples of DWT plots computed by means of Mallat's FWT algorithm based on the Daubechies wavelet with $N_\psi = 2$.  }

\subsection{Synchrosqueezing wavelet transform}\label{s:synchrosqueezing_transform}

In applications, many recorded signals $x(t)$ can be modeled as a sum of a number $\kappa$ of Intrinsic Mode Functions (IMFs), i.e., one can express
\begin{equation}\label{e:signal=AM-FM}
x(t) = \sum^{\kappa}_{\ell=1} A_\ell(t) \cos\big( \phi_{\ell}(t)\big).
\end{equation}
In \eqref{e:signal=AM-FM}, for each IMF the change in time of the amplitude $A_{\ell}(t)$ and of the (instantaneous) frequency term $\phi'_{\ell}(t)$ is much slower than that of $\phi_{\ell}(t)$ itself. For this type of signals, it can be demonstrated that standard time-frequency representations -- e.g., the WFM and the wavelet transform -- are not well localized in the time–frequency plane~\cite{daubechies2011synchrosqueezed}. The celebrated Empirical Mode Decomposition (EMD) algorithm~\cite{huang:etal:1998} was put forth as a methodology for the time-frequency analysis of such multi-component signals. The usefulness of EMD was established in a wide range of applications including meteorology and medical research. However, EMD contains heuristic and ad hoc elements that render it opaque to rigorous mathematical analysis.

The \emph{Synchrosqueezing (Wavevet) Transform (SST)} ~\cite{daubechies2011synchrosqueezed} is a variant of the CWT that captures the philosophy of the EMD, while being amenable to mathematical analysis. The SST reallocates energy to their more precise locations in the time-frequency plane, hence sharpening the signal representation vis-à-vis the CWT~\cite{daubechies:maes:1996}.

To compute the SST, first estimate the instantaneous  frequency  as
\[
\omega_x(s,u)
= \begin{cases}{-{\mathbf i}\, }
\dfrac{\partial_u W_x(s,u)}{W_x(s,u)}, & \text{if } W_x(s,u)\neq 0, \\[8pt]
0, & \text{otherwise.}
\end{cases}
\]

In the simplest case of a purely harmonic signal $x(t) = A \cos(\omega t)$, it can be shown that $\omega_x(s,u) = \omega$, as desired~\cite{daubechies2011synchrosqueezed}.
Then, the SST is defined by transferring the information from the time–scale to the time–frequency planes, namely,
\begin{equation}\label{e:Tx(omega,u)}
T_x(\omega, u)
= \int_{A(u)} W_x(s,u)\, s^{-3/2}\,
\delta\!\big(\omega_x(s,u) - \omega\big)\, ds.
\end{equation}
In \eqref{e:Tx(omega,u)}, $\delta(\cdot)$ is the Dirac delta -- concentrating energy where the estimated frequency matches  $\omega$ --, $s^{-3/2}$ is a normalization factor,
and \[A(u)=\{s\,|\, W_x(s,u)\neq 0\}.\]
In  numerical computations, $\delta(\cdot)$   is replaced by a finite binning into small frequency intervals of length  $\Delta \delta$.

The 2D-heat map depicting  the amplitude $|T_x(\omega, u)|$ of the SST is the
\emph{synchrosqueezing scaleogram}. This represents the time–frequency (or time–scale) visualization of a signal after applying synchrosqueezing.
It allows one to identify the dominant frequency at each instant of time. If $\omega$ is a dominant frequency, then
\[T=\frac{1}{\omega}\]
is its characteristic period. {For examples of SST scaleograms {based on the complex Morlet wavelet}, see Figs.~\ref{fig:DWT_simplified_LPPLS}, \ref{fig:DWT_LPPLS} and \ref{fig:DWT_noisy_LPPLS}.}


\subsection{Application of wavelet analysis to synthetic and financial signals}
\label{sec:application}
In this paper, we use the CWT,  DWT and the SST  to determine the size of the sliding window to be used in the TDA pipeline.

In Sections~\ref{sec:S_LPPLS}, \ref{sec:LPPLS}, \ref{sec:N_LPPLS} below,  we use several versions of the LPPLS signal to calibrate the method.



We examine the high-frequency components $f$ with significant power that appear in the scalograms for the CWT and SST and in the reconstructed detail components of the DWT. For each such frequency $f$,  the corresponding characteristic period is $T=1/f$.  In the TDA analysis,  the window size $w$ is chosen to be  equal to  the characteristic period $T$.
We typically avoid the highest frequencies, since they may be due to noise and also because they yield very short window sizes $w$ that are not suitable for the TDA analysis.

The reason to focus on high frequency components is that in the LPPLS model there is a shift from low frequencies to high frequencies prior to the critical time. Also,  in financial time series, such a shift may signal increased short-term variability and market turbulence, which can accompany transitions between market regimes.

Since our approach does not prescribe a specific choice of high frequencies, we consider a range of frequencies and define the corresponding window sizes $w_1, \ldots, w_s$.

For each window size $w_k$, we set the corresponding delay $\tau_k=\lceil \frac{w_k}{2 N} \rceil$, where $\lceil \cdot \rceil $ denotes the ceiling function, and $N$ is the embedding dimension.

We then apply the TDA pipeline for each window size $w_k$ and delay $\tau_k$.

Constructing a range of window sizes  also allows distinguishing between  persistent topological features, which appear across several frequencies, and transient features, that only appear at  specific frequencies.

For easier visualization, we also compute the average of the  normalized time series of the $L^1$ norms of the persistence landscapes.

\section{Numerical experiments}
In Section~\ref{sec:synthetic}, we consider a simplified LPPLS signal (Section \ref{sec:S_LPPLS}),
a realistic LPPLS signal (Section \ref{sec:LPPLS}), and a noisy LPPLS signal (Section \ref{sec:N_LPPLS}). We apply the method described in Section~\ref{sec:wavelet} to select a range of relevant frequencies and the corresponding periods. We then apply the TDA pipeline to these signals, using the window sizes and the corresponding delays resulting from the procedure. Finally, we use change-point detection to confirm the emergence of spikes in the norms of the persistence landscapes prior to the critical time.

In Section~\ref{sec:real}, we illustrate this procedure on two financial data sets: the S\&P 500 index before the 2008 market crash and Bitcoin before the 2018 cryptocurrency market crash. For both data sets, we observe spiking in the norms of the persistence landscapes prior to the financial crash.

Throughout this section,  {all plots for the DWT (Daubechies, $N_{\psi} = 2$), CWT (complex Morlet) and SST (complex Morlet)} were generated, respectively, by means of the \textbf{R} packages \texttt{waveslim}, \texttt{WaveletComp} and \texttt{SynchWave}.

\subsection{Synthetic data}
\label{sec:synthetic}

\subsubsection{Simplified LPPLS model}
\label{sec:S_LPPLS}

We first consider a simplified LPPLS model given by \eqref{eqn:LPPLS_expected} with $A=B=0$,  $m=0$, and $\phi=0$, so
\begin{equation}
\begin{split}
x(t)=& \hspace{1mm}C \cos \big(\omega\ln (t_c-t)\big).
\end{split}
\label{eqn:LPPLS_simplified}
\end{equation}

In the formalism \eqref{e:signal=AM-FM}, we can write
$$
x(t) = C \cos\big(-\omega\ln (t_c-t)\big) =: C \cos\big(\phi(t)\big),
$$
where
\begin{equation}\label{e:LPPLS_phi'(t)}
\phi'( t) = \frac{\omega}{t_c - t} \rightarrow \infty, \quad t \rightarrow t^{-}_c.
\end{equation}
Intuitively, \eqref{e:LPPLS_phi'(t)} indicates that the instantaneous frequency becomes explosive as the system approaches the critical moment $t_c$.\\

\noindent \textbf{Remark.}  As pointed out in Section~\ref{s:synchrosqueezing_transform}, mathematically speaking the IMF framework \eqref{e:signal=AM-FM} only applies when $|\phi''(t)| \ll  |\phi'(t)|$ (cf.\ Definition 3.1 in~\cite{daubechies2011synchrosqueezed}). This condition undergirds the notion of a slowly moving instantaneous frequency. In the case of the LPPLS model, the exact opposite is true, i.e., $|\phi''(t)| \gg  |\phi'(t)|$ as $t \rightarrow t^{-}_c$. However, in this paper we make use of the SST as an exploratory tool.\\

We generate a sample time series
$X=\{x_0,\ldots, x_{L-1}\}$  of \eqref{eqn:LPPLS_simplified}
with $L = 637$, $C = 4.372e-05$ and $\omega = 6.889e+00$ (these are realistic parameter values; see Section \ref{sec:LPPLS}).

\begin{figure}
\centering
\begin{minipage}[c]{0.48\textwidth}
    \centering
    \includegraphics[width=\textwidth]{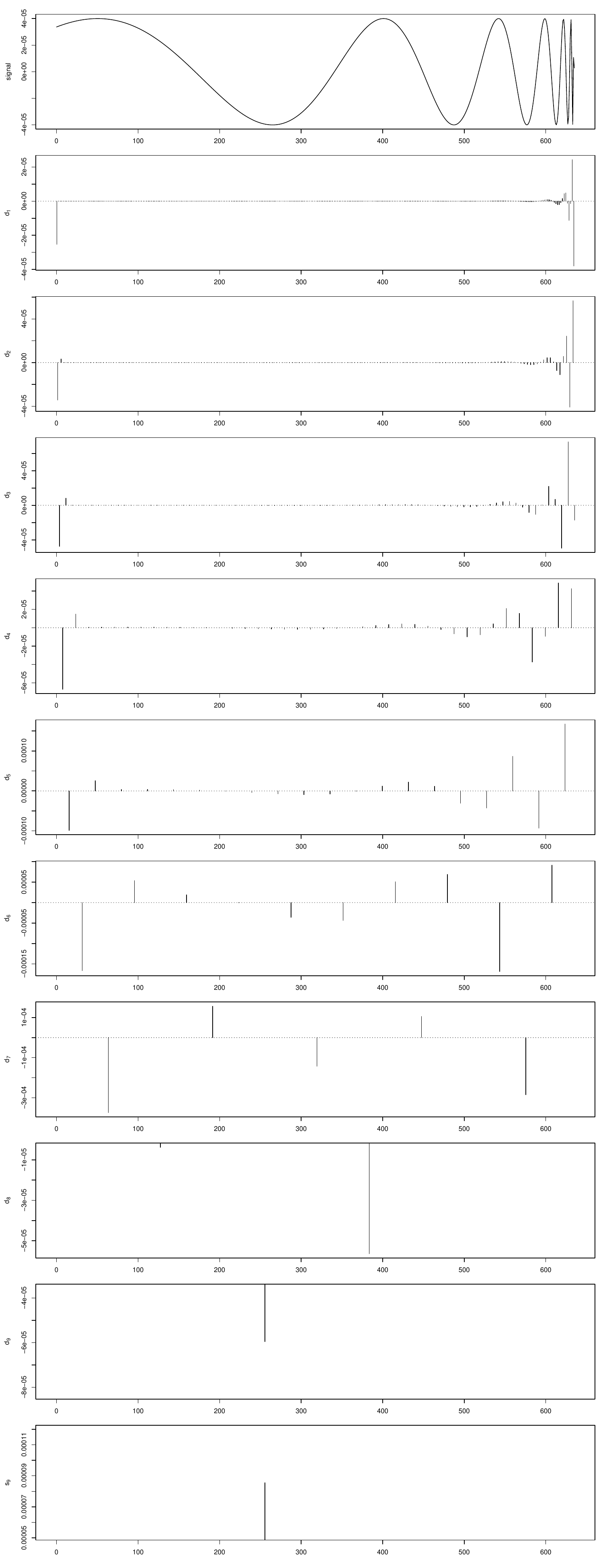}
\end{minipage}
\hfill
\begin{minipage}[c]{0.48\textwidth}
    \centering
    \includegraphics[width=\textwidth]{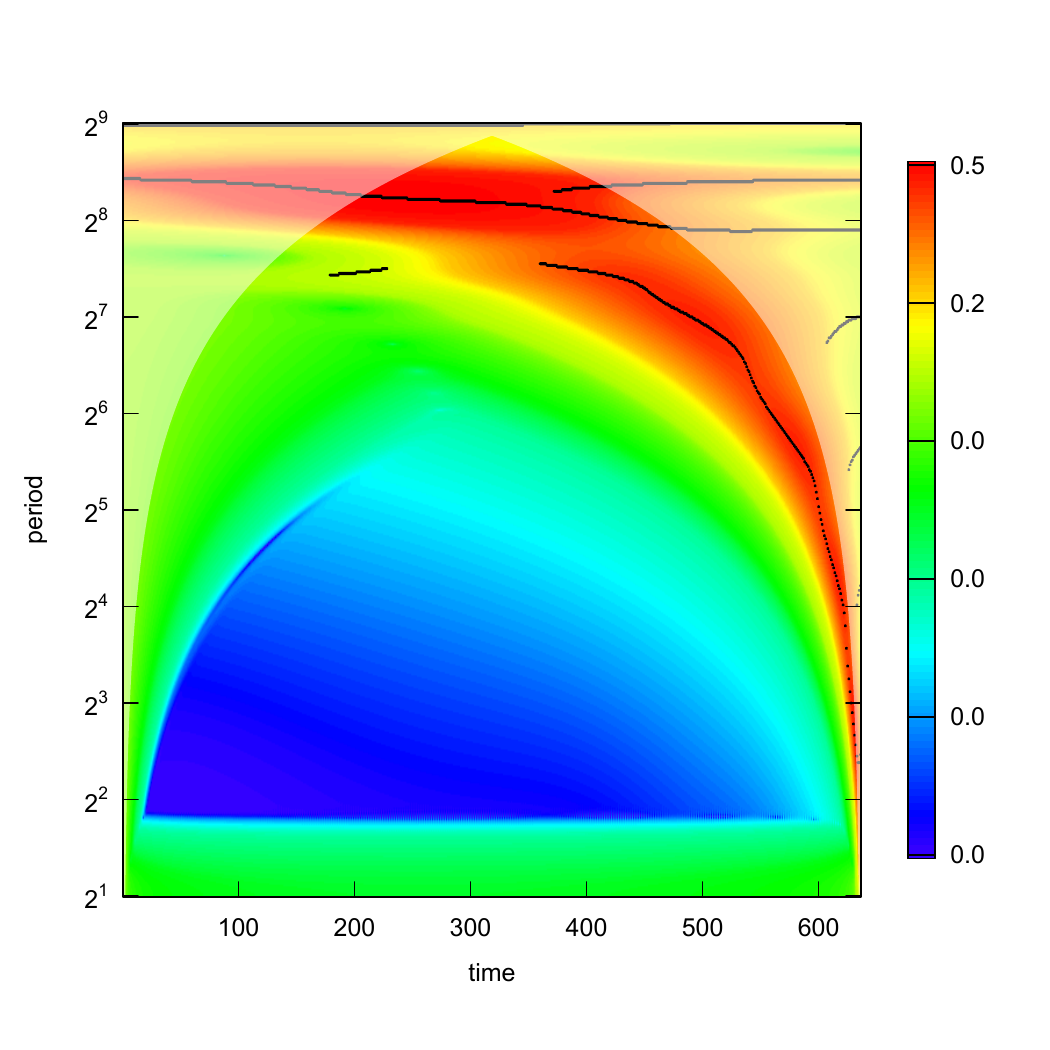}
    \vspace{0.5em}
    \includegraphics[width=0.95\textwidth]{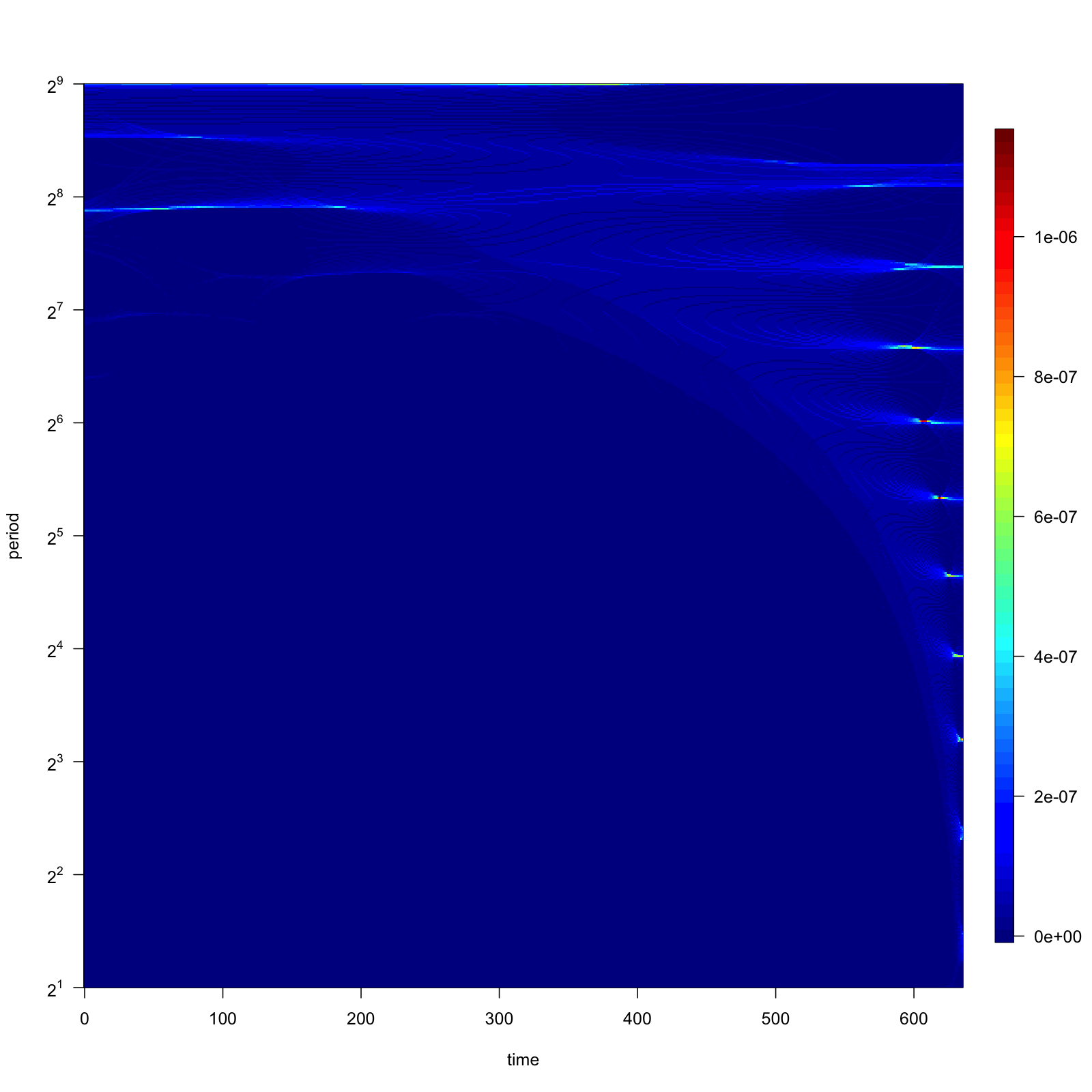}
\end{minipage}
\caption{\textbf{Simplified LPPLS signal.}
\textbf{Left:} Time series and DWT -- the detail components \(d_1,\ldots,d_9\) and the approximation component \(s_9\) versus time.
\textbf{Top Right:} CWT scaleogram.    \textbf{Bottom Right:} SST  scaleogram.
Both panels show characteristic periods versus time.
}
\label{fig:DWT_simplified_LPPLS}
\end{figure}

\textbf{Wavelet Analysis.} In Fig.\ \ref{fig:DWT_simplified_LPPLS} (left), the qualitative behavior of the simplified LPPLS model is illustrated by a sequence of DWT detail plots, ordered from the finest (\(j=1\)) to the coarsest (\(j=9\)) time scale, corresponding to progressively longer characteristic periods. The initial low-frequency behavior of the signal is clearly reflected in the detail plots  for $j = 7$ and $j = 6$. As time progresses and the instantaneous frequency accelerates, there is temporally local energy transfer from larger to smaller time scales. In fact, towards the end of the period the detail plots for $j = 2$ and $j = 1$ most accurately reflect the rapid oscillations in the signal.

Precisely due to its discrete character, the DWT does not allow for keeping track of the smooth evolution of the instantaneous frequency.  By contrast, Fig.\ \ref {fig:DWT_simplified_LPPLS} (Top Right) shows that the CWT generally manages to depict the growth of the instantaneous frequency (see \eqref{e:LPPLS_phi'(t)}) by means of the red region and its quasi-concave dark crest. The strong mode around $2^8$ -- which, in truth, should connect with the quasi-concave dark crest -- is an artifact of the relatively low frequency value of $\omega$, causing the CWT to interpret it as the presence of a fixed mode over most of the initial time period.

In turn, the SST scaleogram is displayed in Fig.\ \ref {fig:DWT_simplified_LPPLS} (Bottom  Right). Note that the high-energy crest as well as the spurious modes appearing towards the end of the time period generally follow the pattern displayed in the CWT plot.

\begin{figure}
\centering
\begin{minipage}[t]{0.48\textwidth}
    \centering
    \includegraphics[width=\textwidth]{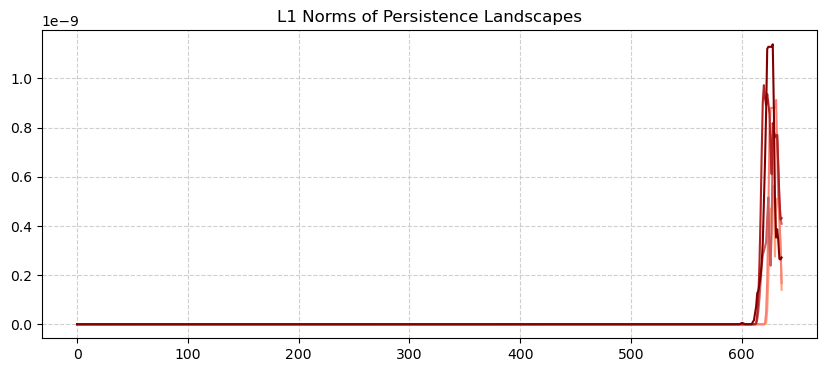}
    \vspace{0.3cm}
    \includegraphics[width=\textwidth]{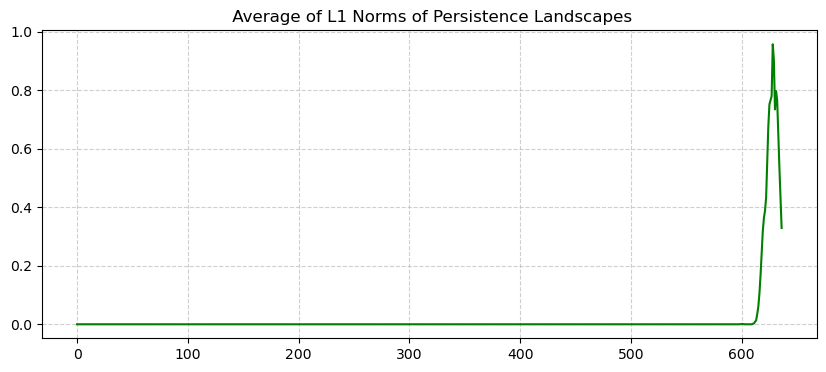}
    \vspace{0.3cm}
    \includegraphics[width=\textwidth]{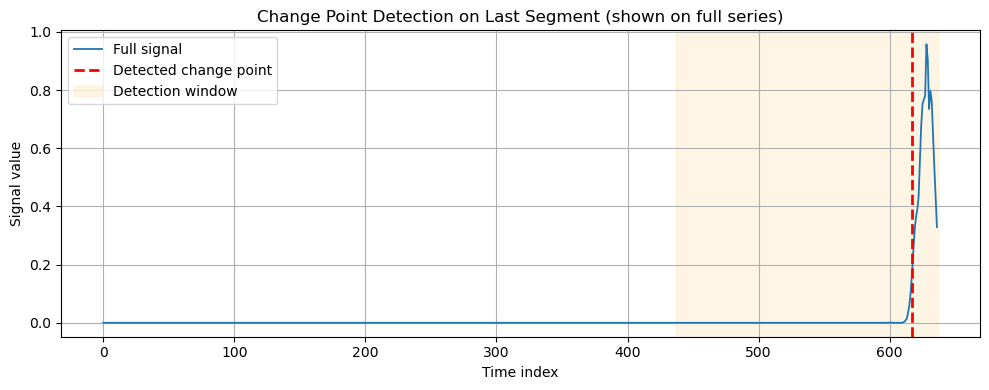}
\end{minipage}
\hfill
\begin{minipage}[t]{0.48\textwidth}
    \centering
    \includegraphics[width=\textwidth]{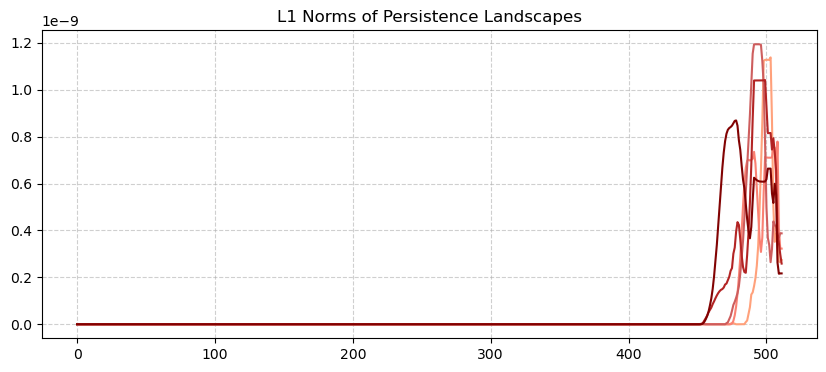}
    \vspace{0.3cm}
    \includegraphics[width=\textwidth]{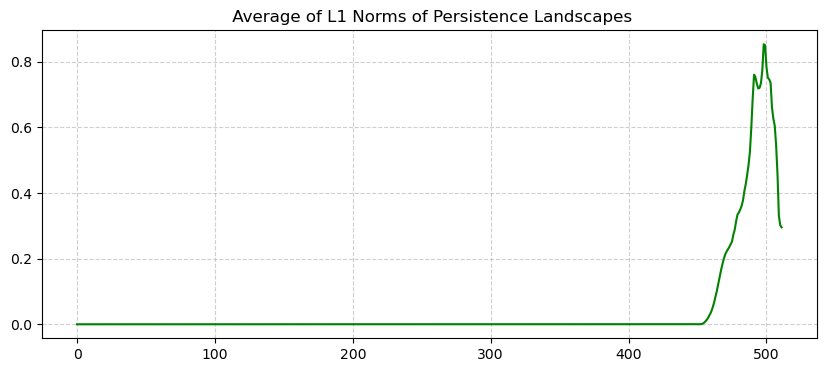}
    \vspace{0.3cm}
    \includegraphics[width=\textwidth]{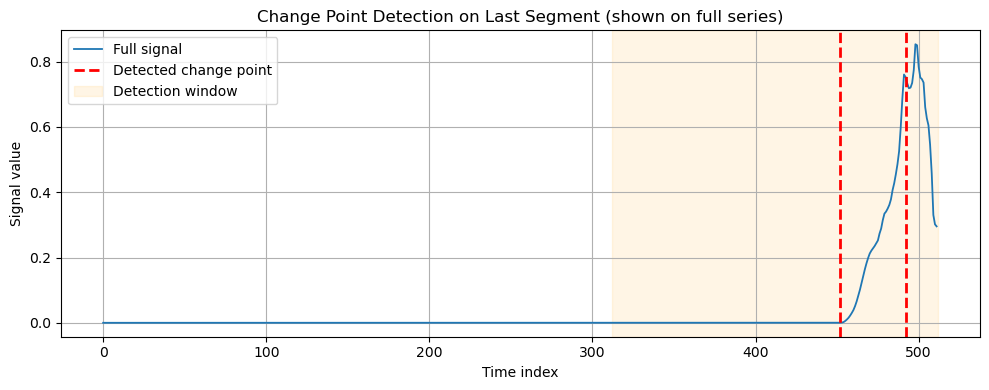}
\end{minipage}
\caption{\textbf{Simplified LPPLS signal.}
\textbf{Left:} $w=  16,20,24,28,32$.
\textbf{Right:} $w=  32,40,48,56,64$.
\textbf{Top:} The $L^1$-norms of persistence landscapes. The colors go from lighter to darker as the window size increases.
\textbf{Middle:} The average of the normalized $L^1$-time series.
\textbf{Bottom: } CPD applied to the average of the normalized $L^1$-time series.
}
\label{fig:TDA_S_LPPLS}
\end{figure}

\textbf{TDA Analysis.} We apply the TDA pipeline to the simplified LPPLS signal.
We follow the procedure described in
Section~\ref{sec:application}.
 Wavelet analysis identifies high frequencies that correspond to  periods as small as $2^1-2^2$. These periods are too small to be used as the sizes of the sliding windows, as they result in very small point clouds that are  unsuitable for the TDA.
 Therefore, we choose  two  slightly larger  ranges $2^4-2^5$ and $2^5-2^6$ for the sliding window:
\[w=   16,20,24,28,32     \textrm { and } w= 32,40,48,56,64 .\]
For each window size, we choose the delay $\tau=\frac{w}{2N}$.
We generate the (not normalized) time-series of the $L^1$ norms of the persistence landscapes for each of these windows. Plotting these time-series together allows us to observe the relative magnitude of each, as well as whether they share common patterns. See Fig.~\ref{fig:TDA_S_LPPLS} (Top Left, Top Right).
Then we take the average of the normalized $L^1$-time series.  See Fig.~\ref{fig:TDA_S_LPPLS} (Middle Left, Middle Right). Finally, we use CPD to estimate the onset of spiking in the normalized \(L^1\)-norm time series prior to the critical time. See Fig.~\ref{fig:TDA_S_LPPLS} (Bottom Left and Bottom Right).

\subsubsection{Realistic LPPLS}
\label{sec:LPPLS}
We now consider an LPPLS signal  with realistic parameters
$A=    1.112e+01$,
$B=    -2.937e-04$,
$C_1=   4.372e-05$,
$C_2=   -3.362e-05$,
$m=    3.003 e-01$.
$\omega= 6.889e+00$,
$tc=   637$.

These parameters were obtained  in a previous work \cite{akingbade2024topological} by fitting the LPPLS model to the Bitcoin
price between  2021-03-22 and 2021-04-16, sampled hourly.
The reason for selecting these dates is that in April 2021, Bitcoin experienced a  crash: after hitting an all-time high of around \$64,000 on April 14, it dropped to approximately  \$49,700 (a decline of roughly 23\%) by  April 23 (within 9 days).
The synthetic LPPLS time series were sampled with a total of
$L= 637$ data points.

\begin{figure}
\centering
\begin{minipage}[c]{0.48\textwidth}
    \centering
    \includegraphics[width=\textwidth]{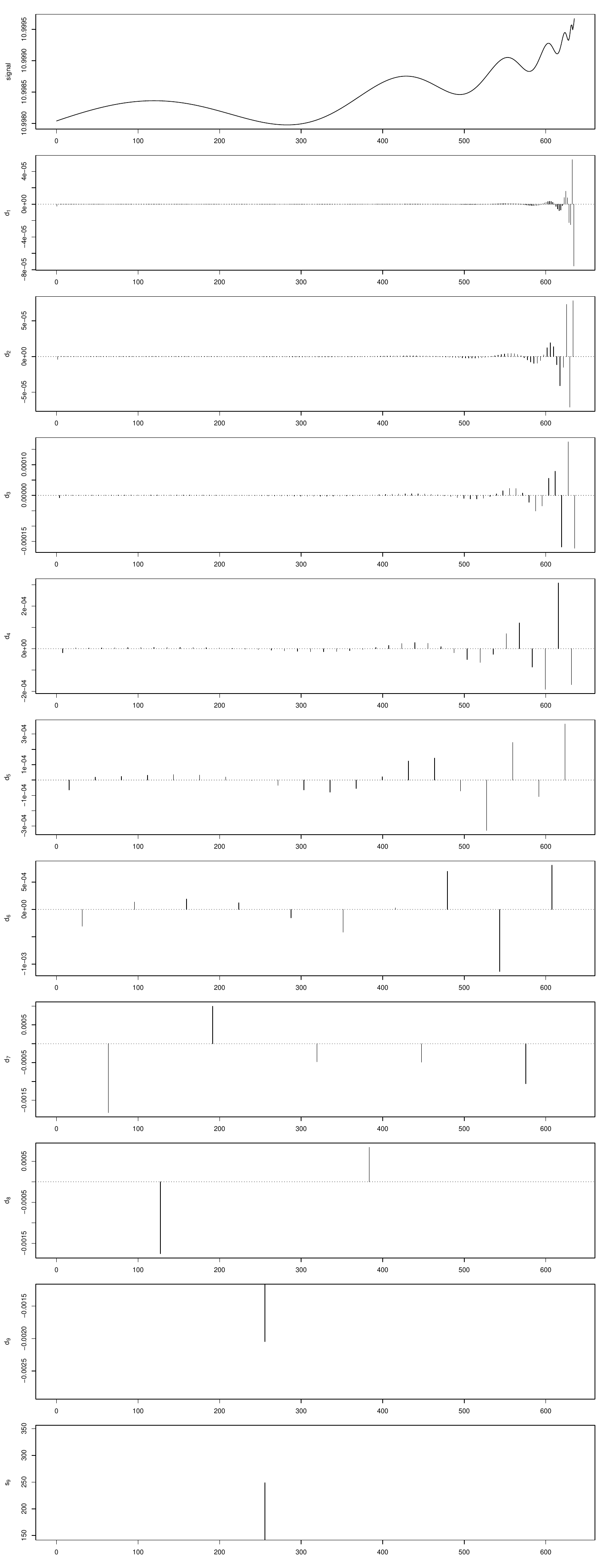}
\end{minipage}
\hfill
\begin{minipage}[c]{0.48\textwidth}
    \centering
    \includegraphics[width=\textwidth]{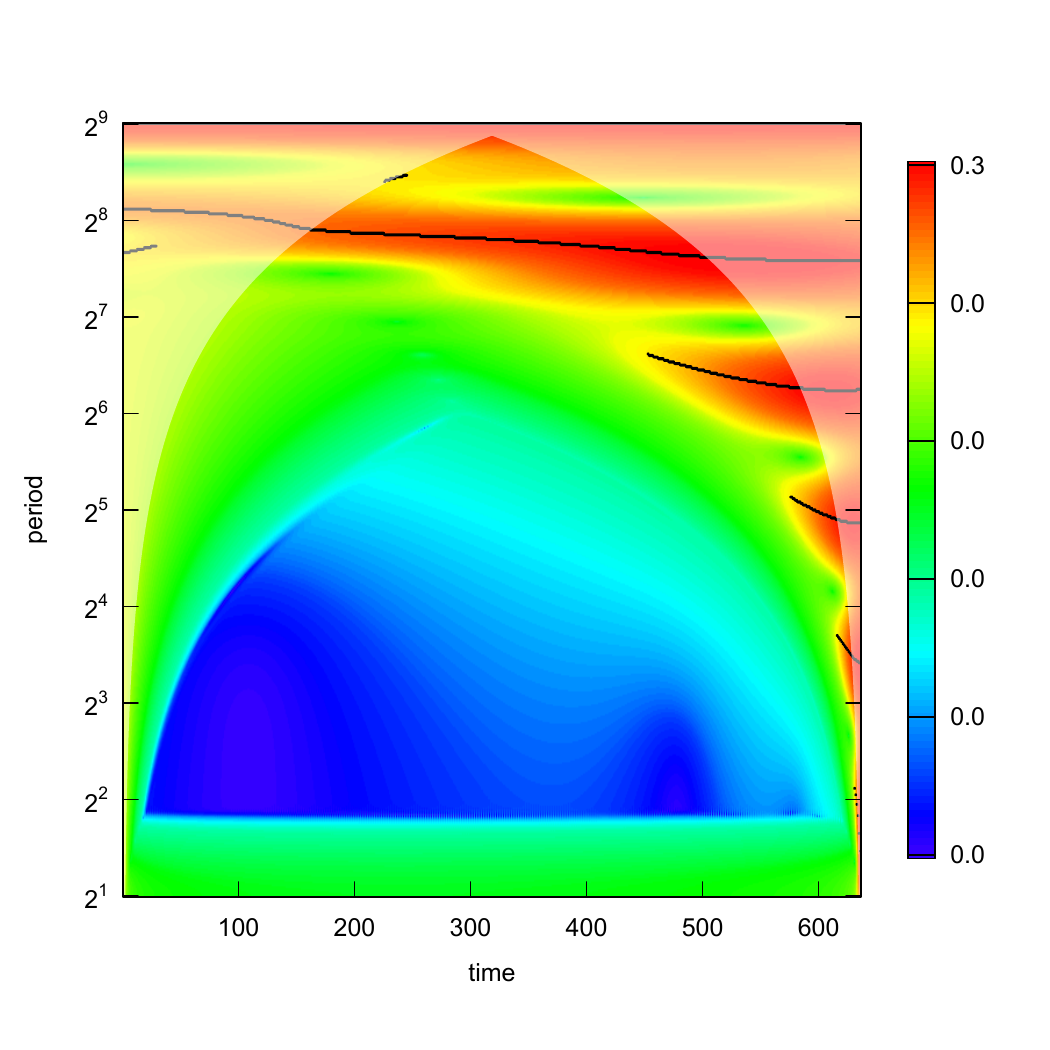}
    \vspace{0.5em}
    \includegraphics[width=0.95\textwidth]{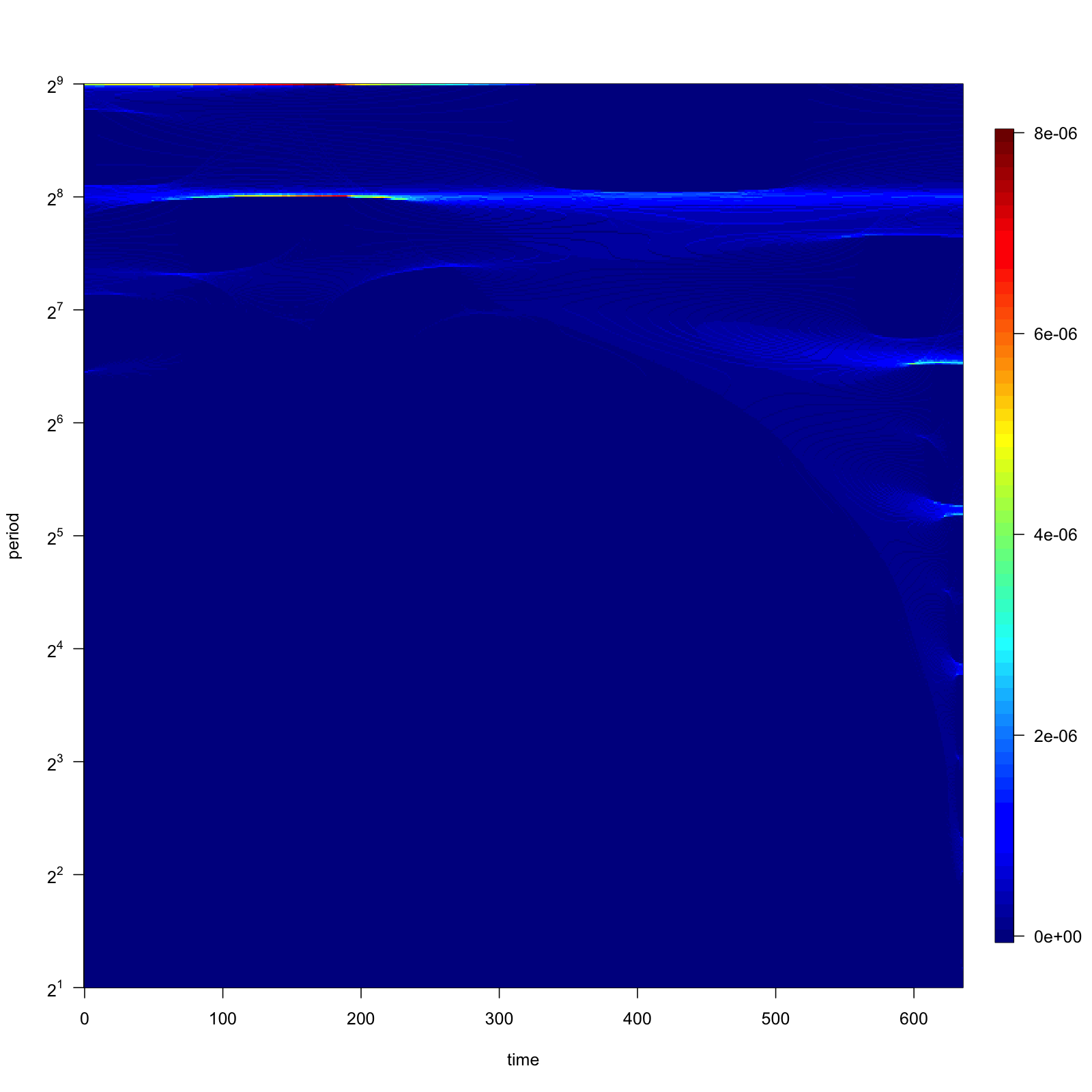}
\end{minipage}
\caption{\textbf{Realistic LPPLS signal.} \textbf{Left:} Time series and DWT.
\textbf{Top Right:} CWT scaleogram. \textbf{Bottom Right:} SST  scaleogram.}
\label{fig:DWT_LPPLS}
\end{figure}

\textbf{Wavelet Analysis.} Fig.\ \ref{fig:DWT_LPPLS} displays the DWT-based analysis of the LPPLS signal.
As in the case of the simplified LPPLS, as time progresses the signal variance transfers from larger to smaller scales in the wavelet domain. The main difference between the simplified LPPLS and the LPPLS cases is that the decrease in the signal amplitude over time in the latter case manifests itself in the form of small-scale wavelet coefficients with decreasing energy. This interesting property highlights the fact that the analysis of the LPPLS model may call for principles diametrically opposed to those of the celebrated Principal Components Analysis methodology (e.g., \cite{vershynin:2018}).
In Fig.\ \ref{fig:DWT_LPPLS} we also show the CWT and SST, which are consistent with the DWT analysis.

\begin{figure}
\centering
\begin{minipage}[t]{0.48\textwidth}
    \centering
    \includegraphics[width=\textwidth]{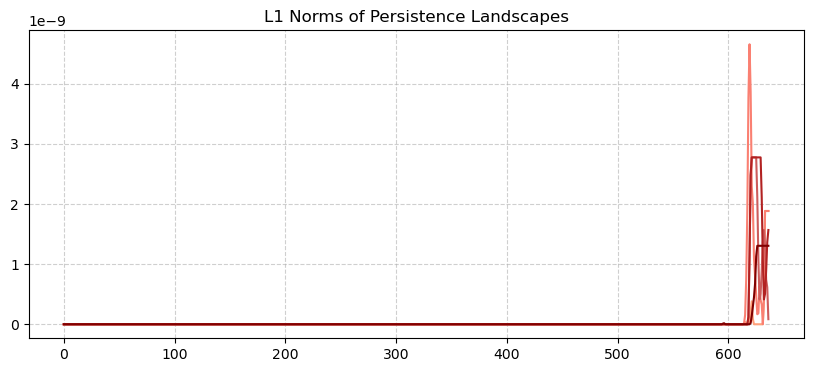}
    \vspace{0.3cm}
    \includegraphics[width=\textwidth]{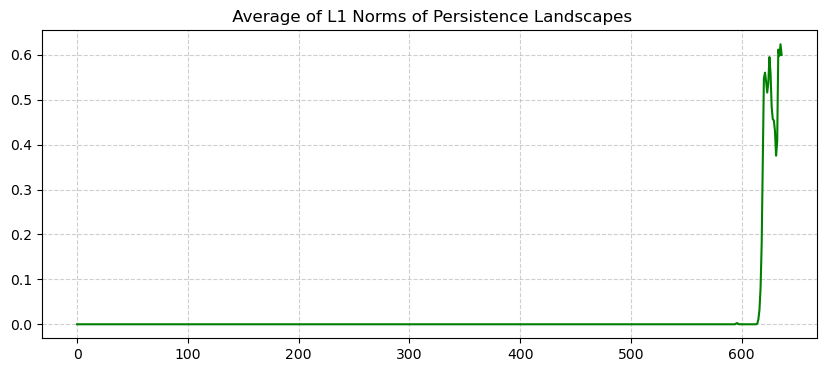}
    \vspace{0.3cm}
    \includegraphics[width=\textwidth]{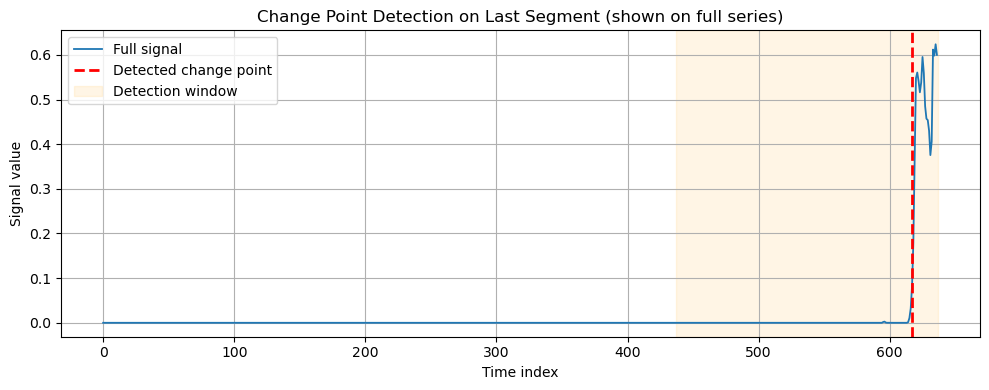}
\end{minipage}
\hfill
\begin{minipage}[t]{0.48\textwidth}
    \centering
    \includegraphics[width=\textwidth]{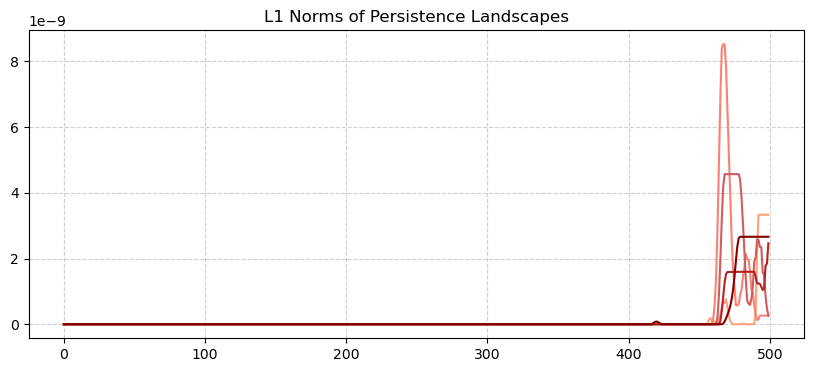}
    \vspace{0.3cm}
    \includegraphics[width=\textwidth]{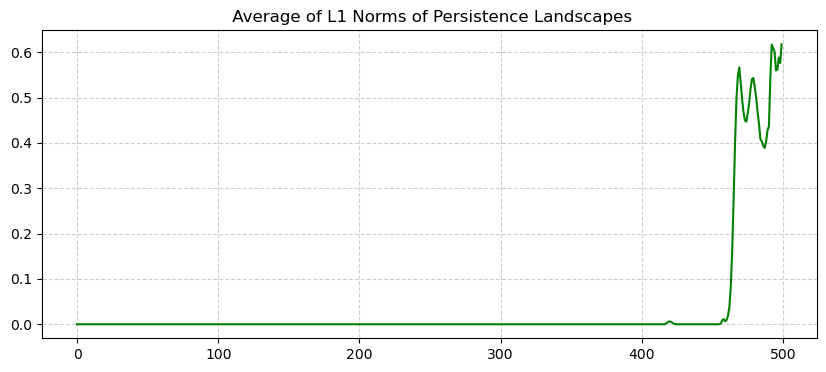}
    \vspace{0.3cm}
    \includegraphics[width=\textwidth]{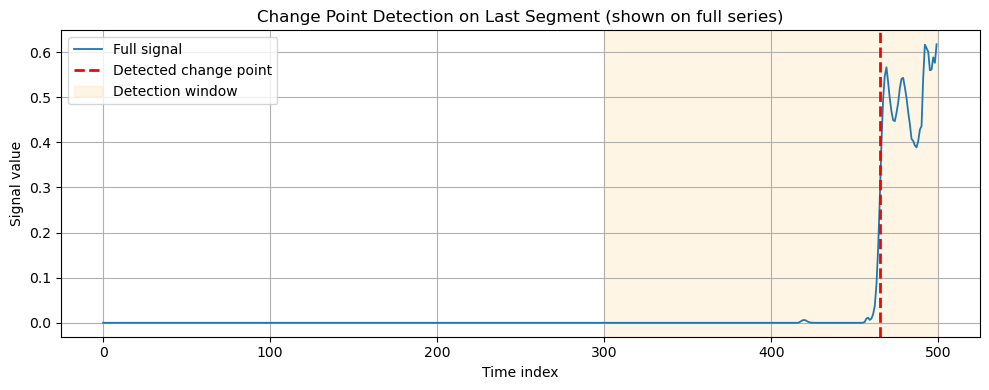}
\end{minipage}

\caption{\textbf{Realistic LPPLS signal.}
\textbf{Left:} $w=  16,20,24,28,32$.
\textbf{Right:} $w=  32,40,48,56,64$.
\textbf{Top:} The $L^1$-norms of persistence landscapes. The colors go from lighter to darker as the window size increases.
\textbf{Middle:} The average of the normalized $L^1$-time series.
\textbf{Bottom: } CPD applied to the average of the normalized $L^1$-time series.
}
\label{fig:TDA_LPPLS}
\end{figure}

\textbf{TDA Analysis.}
We apply the TDA pipeline to the  LPPLS signal, similarly to Section \ref{sec:S_LPPLS}.  For the sliding window, we use the same  ranges as for the simplified LPPLS:
\[w=  16,20,24,28,32     \textrm { and } w= 32,40,48,56,64 .\]
See Fig.~\ref{fig:TDA_LPPLS}.
We observe strong spiking in the $L^1$-time series prior to the critical time.

\subsection{Noisy LPPLS}
\label{sec:N_LPPLS}

We now  take the LPPLS signal from Section~\ref{sec:LPPLS}  and add noise from a Gaussian distribution with $\mu=0$ and $\sigma=1e-4$.

\begin{figure}
\centering
\begin{minipage}[c]{0.48\textwidth}
    \centering
    \includegraphics[width=\textwidth]{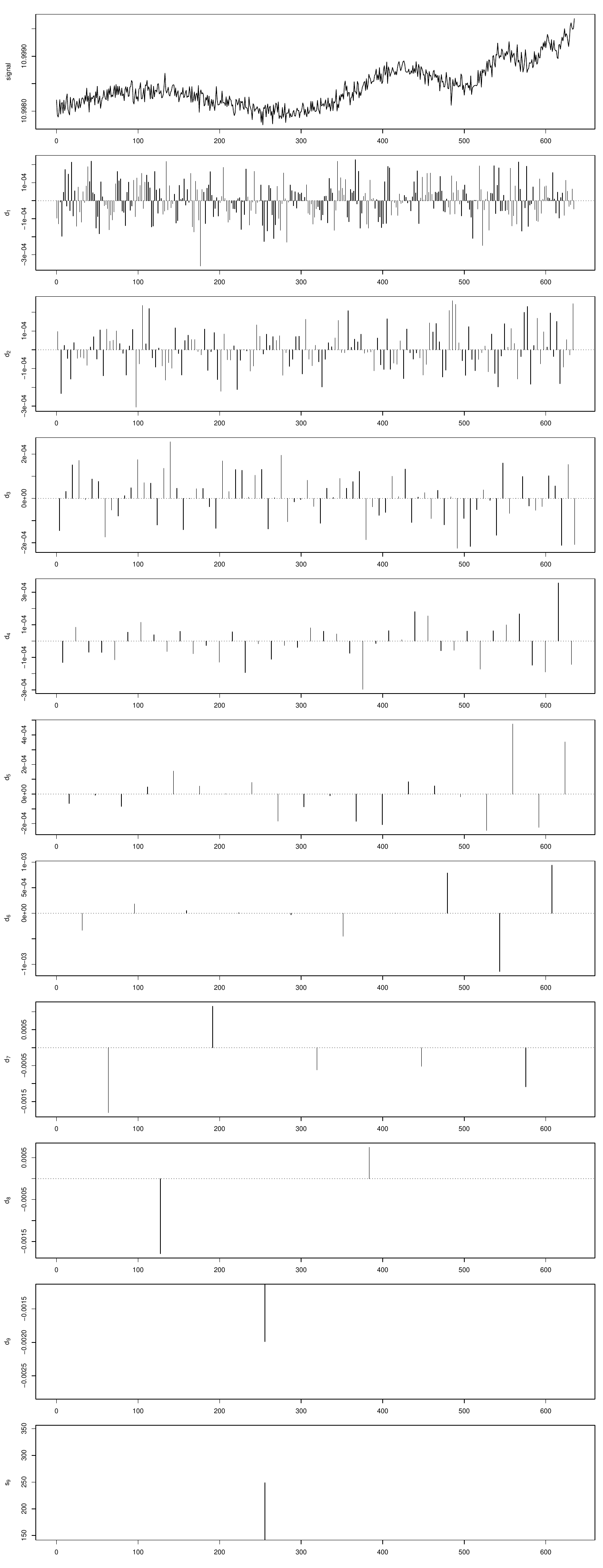}
\end{minipage}
\hfill
\begin{minipage}[c]{0.48\textwidth}
    \centering
    \includegraphics[width=\textwidth]{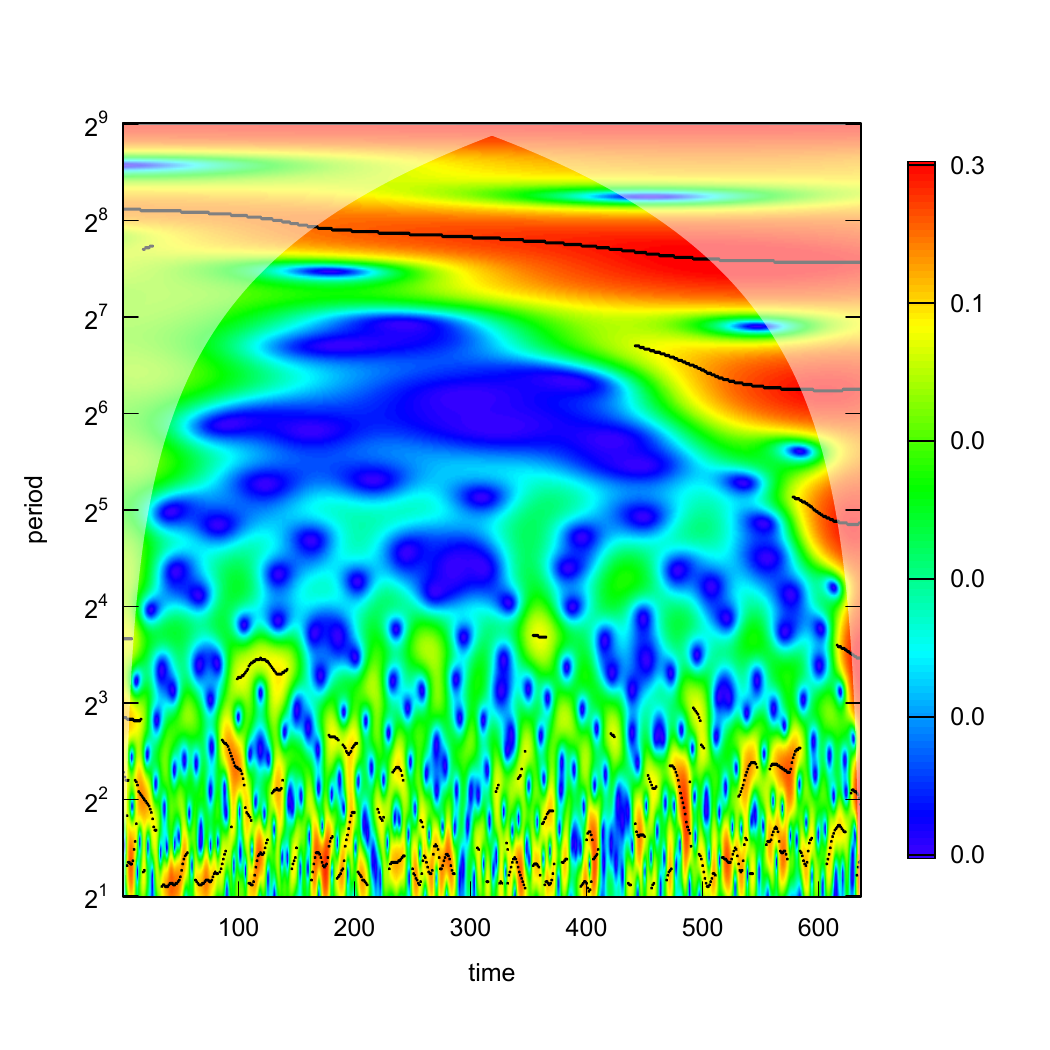}
    \vspace{0.5em}
    \includegraphics[width=0.95\textwidth]{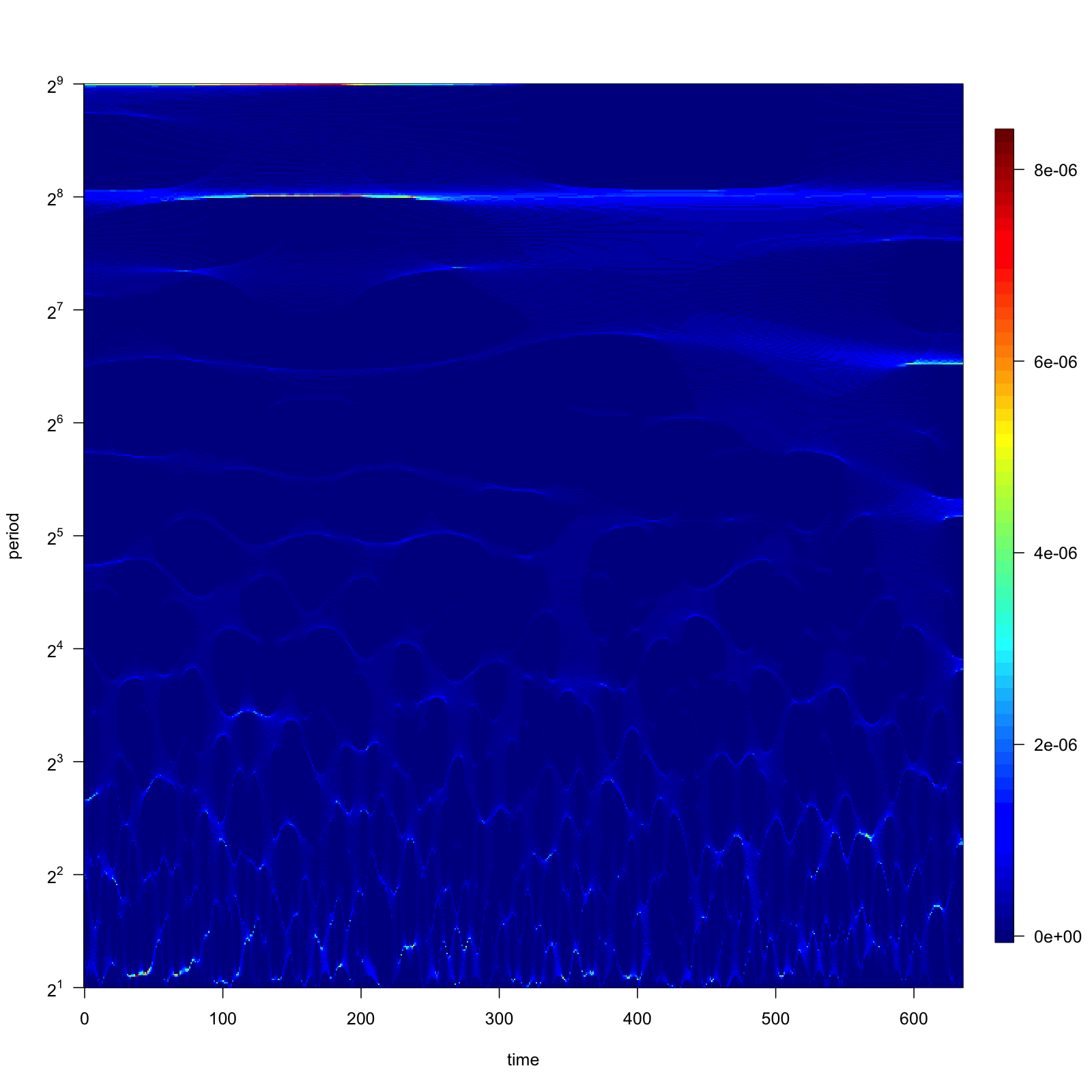}
\end{minipage}
\caption{\textbf{Noisy LPPLS signal.} \textbf{Left:}
Time series and DWT.
\textbf{Top Right:} CWT scaleogram. \textbf{Bottom Right:} SST  scaleogram.}
\label{fig:DWT_noisy_LPPLS}
\end{figure}

\textbf{Wavelet Analysis.}
Fig.\ \ref{fig:DWT_noisy_LPPLS} shows the DWT-based analysis of the noisy LPPLS signal. By comparison to Fig.\ \ref{fig:DWT_LPPLS} (for the LPPLS signal), as expected the plots generally look qualitatively similar for large and medium scales. However, for the smaller scales $j = 1$ and $j = 2$, the plots in Fig.\ \ref{fig:DWT_noisy_LPPLS} are not very informative. This naturally follows from the fact that the energy levels of both the noise and wavelet coefficients are comparable at those scales.  Similar conclusions are obtained from the CWT and SST plots.

We note that, since the noise is small, the synchrosqueezing method is still able to accurately extract the dominant frequency.
 Under a higher noise level, e.g., $\sigma=1e-3$, additional simulations (not shown) indicate that the SST time-frequency plot becomes significantly less informative.


\begin{figure}
\centering
\begin{minipage}[t]{0.48\textwidth}
    \centering
    \includegraphics[width=\textwidth]{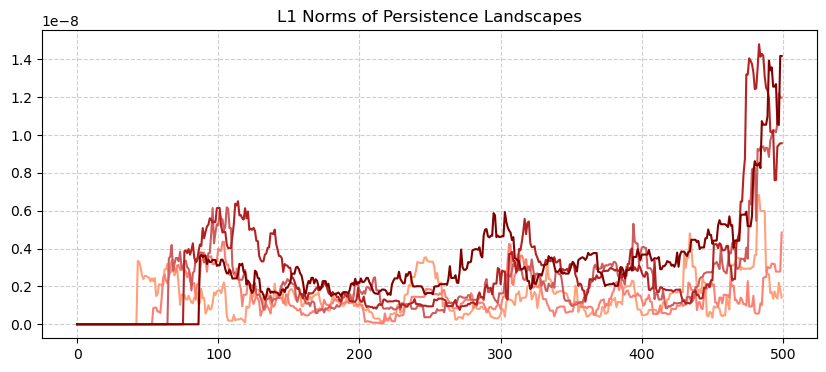}
    \vspace{0.3cm}
    \includegraphics[width=\textwidth]{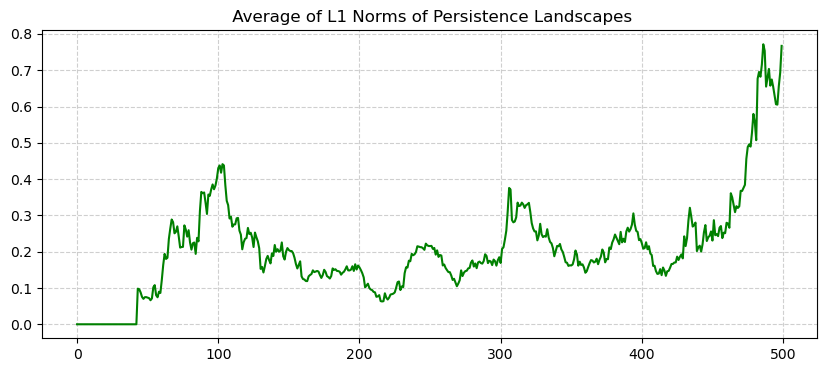}
    \vspace{0.3cm}
    \includegraphics[width=\textwidth]{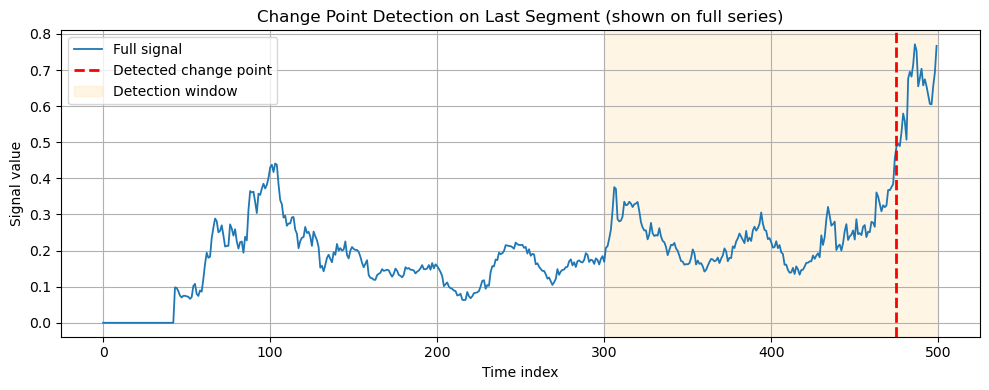}
\end{minipage}
\hfill
\begin{minipage}[t]{0.48\textwidth}
    \centering
    \includegraphics[width=\textwidth]{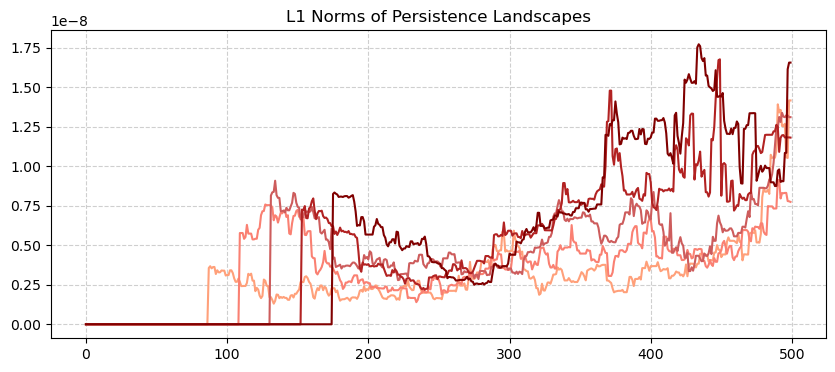}
    \vspace{0.3cm}
    \includegraphics[width=\textwidth]{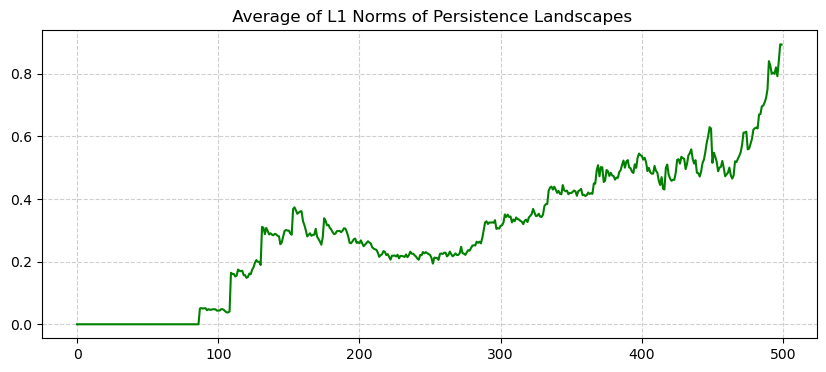}
    \vspace{0.3cm}
    \includegraphics[width=\textwidth]{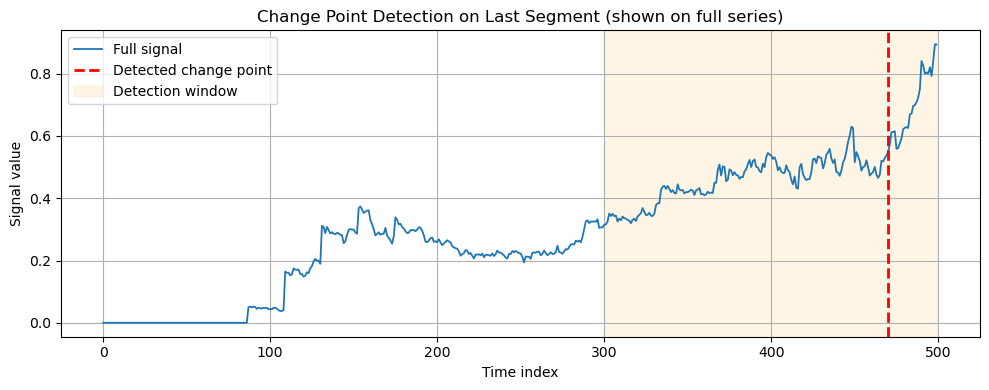}
\end{minipage}
\caption{\textbf{Noisy LPPLS signal.}
\textbf{Left:} $w=  32,40,48,56,64$.
\textbf{Right:} $w= 64, 80, 96, 112, 128$.
\textbf{Top:} The $L^1$-norms of persistence landscapes. The colors go from lighter to darker as the window size increases.
\textbf{Middle:} The average of the normalized $L^1$-time series.
\textbf{Bottom: } CPD applied to the average of the normalized $L^1$-time series.
}
\label{fig:TDA_N_LPPLS}
\end{figure}

\textbf{TDA Analysis. }
We apply the TDA pipeline to the noisy  LPPLS signal, similarly to Sections \ref{sec:S_LPPLS} and \ref{sec:LPPLS}.  For the sliding window, we can still use the ranges:
\[w=  32,40,48,56,64 \textrm{ and } w= 64, 80, 96, 112, 128.\]
See Fig.~\ref{fig:TDA_N_LPPLS}.
In comparison to the non-noisy LPPLS signal, we observe a slower growth of the $L^1$-time series over time.
The smaller window sizes (corresponding to higher frequencies) capture stronger spikes  near the critical time.

\newpage
\subsection{Real data}
\label{sec:real}
\subsubsection{S\&P 500 -- the 2008 market crash}
\label{sec:SP500}
The 2007–2008 financial crisis was driven by the collapse of the U.S. housing bubble and the subsequent failure of some major financial institutions. This turmoil spread across global  markets. The S\&P500 reflected this turmoil, as it  fell by more than 50\% from its 2007 peak to its March 2009 low.

Here we analyze the daily adjusted close of the S\&P 500 index between  between 2006-01-03 and 2008-09-15, the latter date corresponding to the Lehman Brothers  bankruptcy.

\begin{figure}
\centering
\begin{minipage}[c]{0.48\textwidth}
    \centering
    \includegraphics[width=\textwidth]{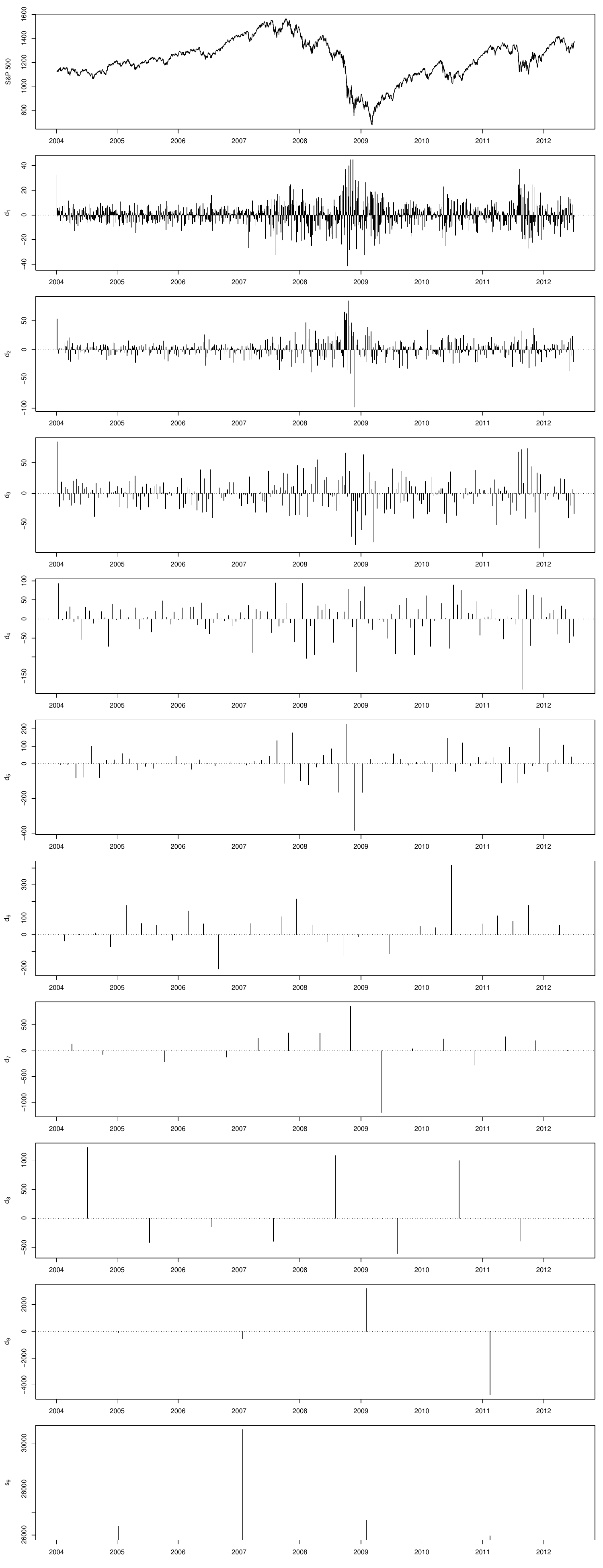}
\end{minipage}
\hfill
\begin{minipage}[c]{0.48\textwidth}
    \centering
    \includegraphics[width=\textwidth]{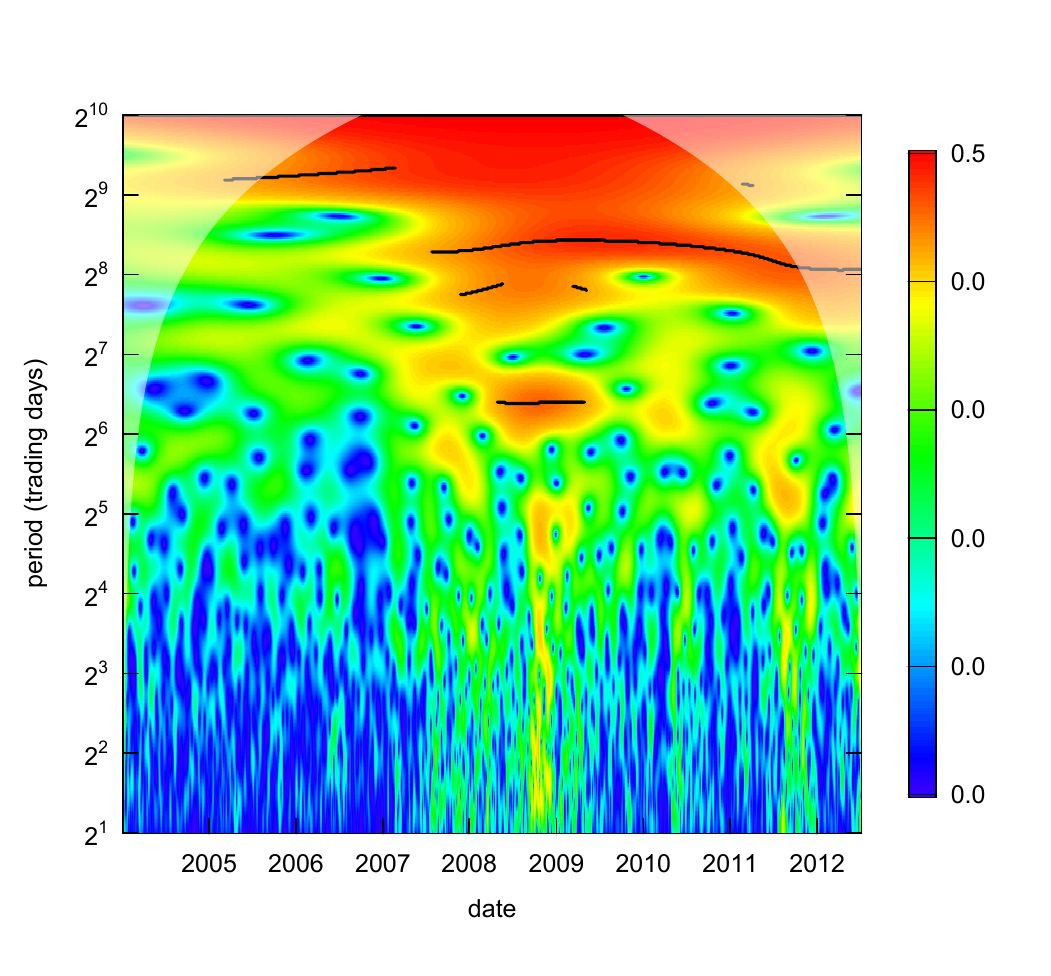}
    \vspace{0.5em}
    \includegraphics[width=0.95\textwidth]{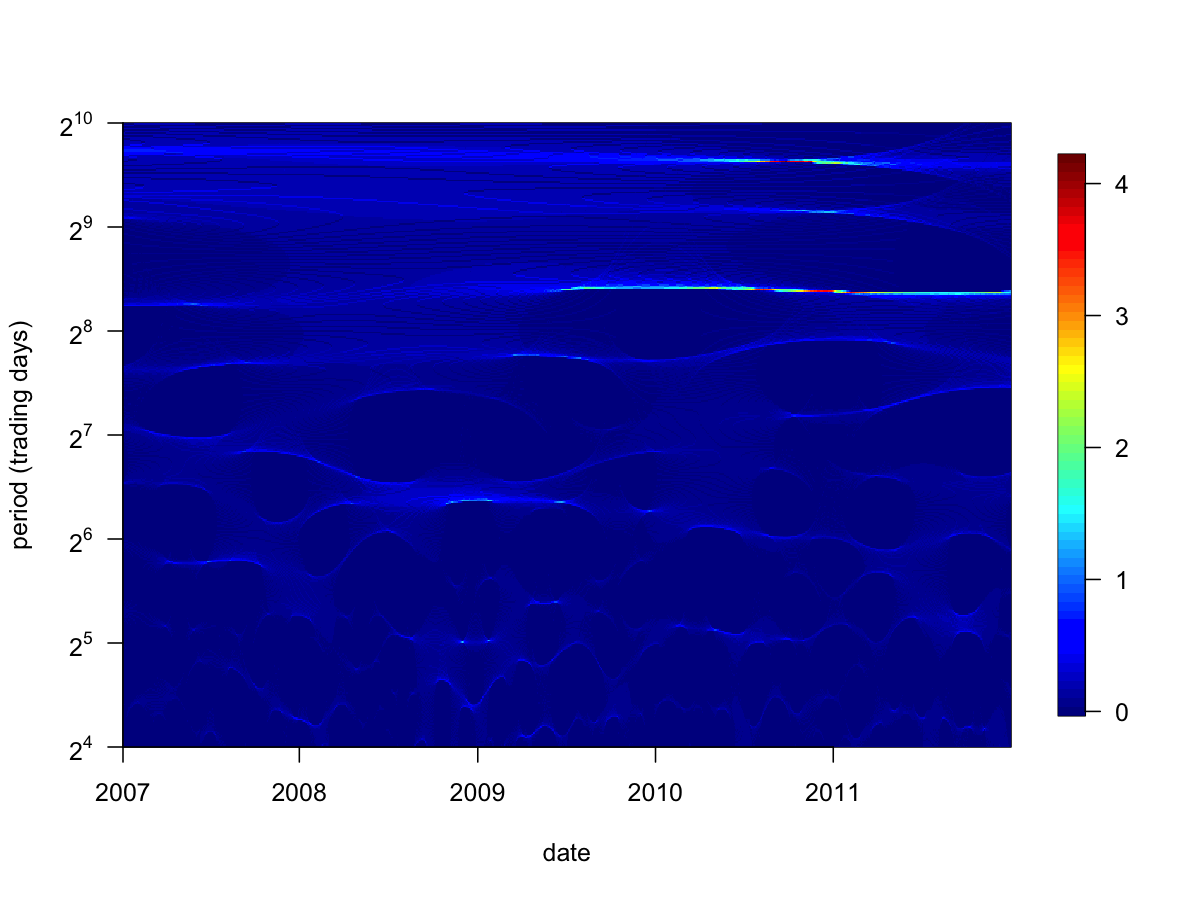}
\end{minipage}
\caption{\textbf{S\&P 500.} \textbf{Left:} Time series and DWT.
\textbf{Top Right:}  CWT scaleogram.  \textbf{Bottom Right.} SWT scaleogram (zoomed image).
{Over the time interval 2008--beginning 2009, the DWT plots and the CWT and SST scaleograms display increasingly high-frequency (small scale/period) activity, as well as energetic low-frequency (large scale/period) components.}
}
\label{fig:DWT_SP500_2004-2012}
\end{figure}

\textbf{Wavelet Analysis.}
Fig.\ \ref{fig:DWT_SP500_2004-2012} depicts the DWT-, CWT-, and SST-based analysis of the S\&P500 signal over the interval 03/01/2004--07/03/2012. In the subinterval of greatest interest (2008-beginning of 2009), the CWT scaleogram displays energy peaks around period $2^8$ -- roughly corresponding to the scale range $2^7$--$2^8$ in the DWT plots -- and also halfway between periods $2^6$ and $2^7$ -- roughly corresponding to the scale range $2^5$--$2^6$ in the DWT plots. As expected, the SST scaleogram tends to display energy peaks significantly concentrated on the crests appearing in the CWT scaleogram. Some relatively high-energy activity is also observed over smaller periods both in the CWT- and SST-scaleograms. Accordingly, a flurry of activity shows up in the smallest-scale DWT plots.

\begin{figure}
\centering
\begin{minipage}[t]{0.48\textwidth}
    \centering
    \includegraphics[width=\textwidth]{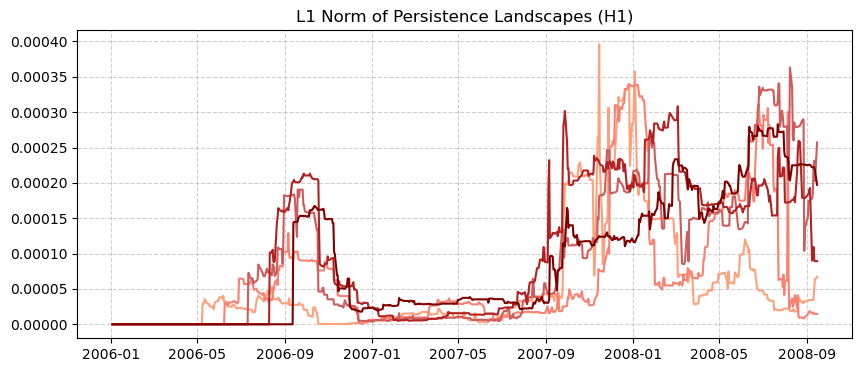 }
    \vspace{0.3cm}
    \includegraphics[width=\textwidth]{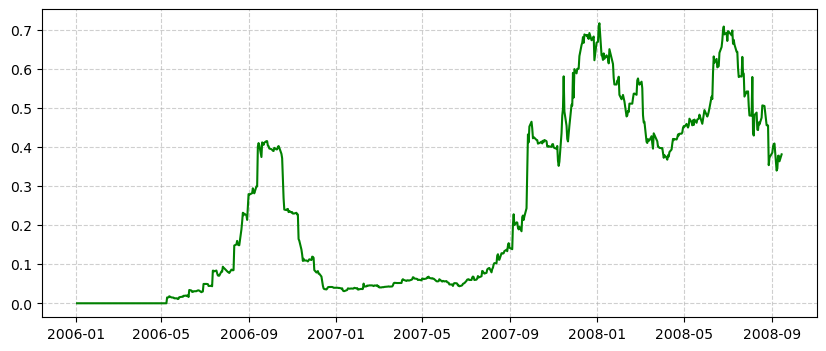 }
    \vspace{0.3cm}
    \includegraphics[width=\textwidth]{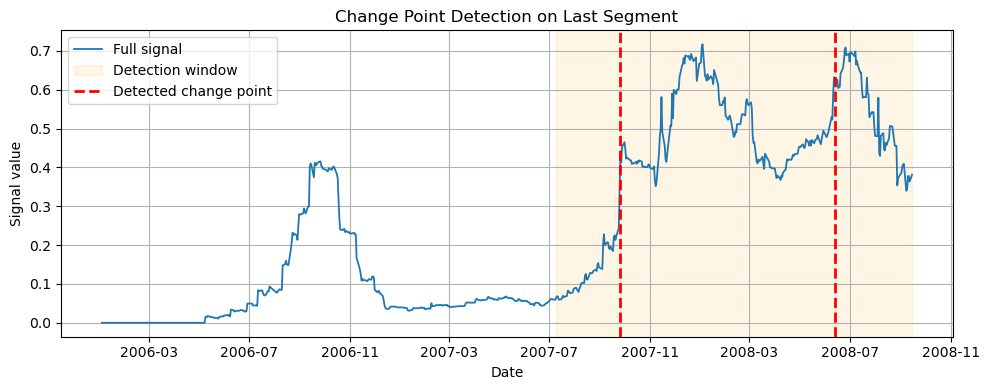 }
\end{minipage}
\hfill
\begin{minipage}[t]{0.48\textwidth}
    \centering
    \includegraphics[width=\textwidth]{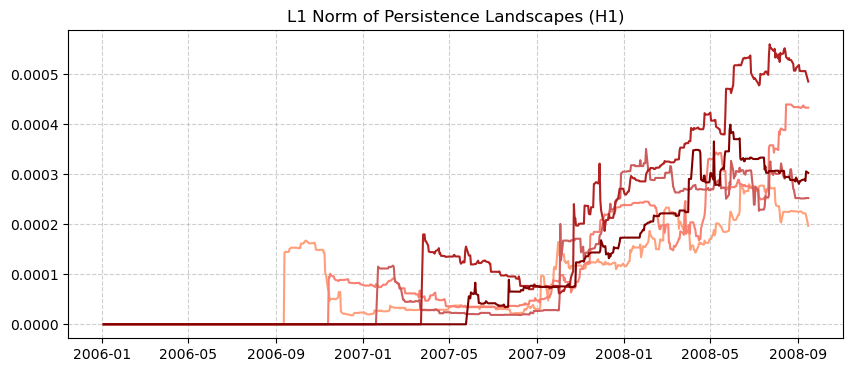 }
    \vspace{0.3cm}
    \includegraphics[width=\textwidth]{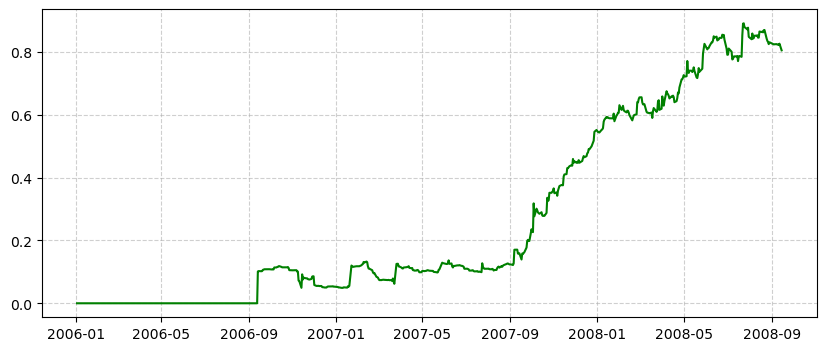 }
    \vspace{0.3cm}
    \includegraphics[width=\textwidth]{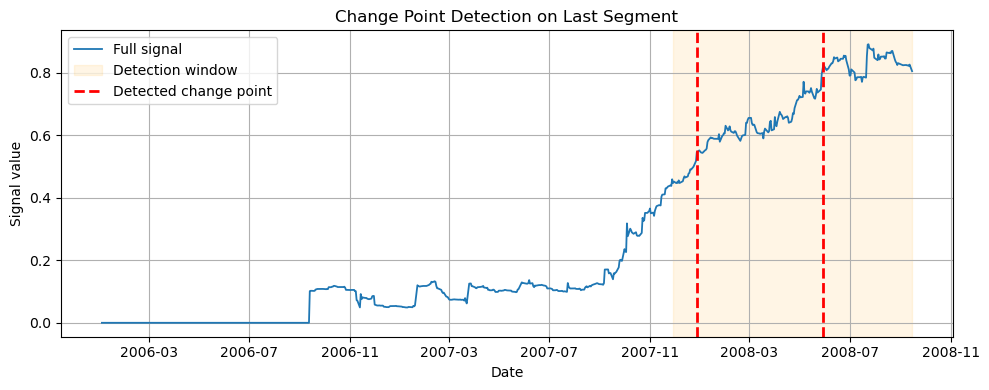 }
\end{minipage}
\caption{\textbf{S\&P 500.} \textbf{Left:}  $w= 64, 80, 96, 112, 128$
\textbf{Right:} $w=  128, 160, 192, 224, 256$.
\textbf{Top:} The $L^1$-norms of persistence landscapes. The colors go from lighter to darker as the window size increases.
\textbf{Middle:} The average of the normalized $L^1$-time series.
\textbf{Bottom: } CPD applied to the average of the normalized $L^1$-time series. }
\label{fig:TDA_SP500}
\end{figure}

\textbf{TDA Analysis.}
We apply the TDA pipeline to the log  of the S\&P 500 index, similarly to Sections \ref{sec:S_LPPLS}, \ref{sec:LPPLS}, and \ref{sec:N_LPPLS}.
 Based on the two ranges of characteristic periods, \(2^6\)–\(2^7\) and \(2^7\)–\(2^8\), indicated by the CWT, we select the following ranges of sliding window sizes:
:
\[w= 64, 80, 96, 112, 128 \textrm { and } w=   128, 160, 192, 224, 256.\]
See Fig.~\ref{fig:TDA_SP500}.

We observe (and  assess via CPD) the occurrence of spiking in the normalized $L^1$-time series prior to the Lehman Brothers'  bankruptcy on September 15, 2008.
The first spike occurs in the fall of 2007 and the second one in the summer of 2008.
The first  spike can be associated with the onset of market instability near the transition from the pre-crisis regime. The  second spike  occurs during a later stage in which financial stress was intensifying, and it precedes the most acute phase of the crisis, i.e., Lehman Brothers' bankruptcy.

\subsubsection{Bitcoin - the 2018 crash }
\label{sec:BTC}
The Bitcoin crash of 2018 was a major event in the history of cryptocurrencies, as it showed the market’s vulnerability to speculative bubbles. Given Bitcoin’s dominant position, its collapse  led to a market-wide crash. Between December 17 and 22, 2017, Bitcoin experienced a sharp decline of approximately 40\% from its historical peak of nearly \$20,000. After a partial recovery to approximately \$17,700 on January 6, 2018, its price resumed its downward trajectory, falling to approximately \$13,800 by January 15, 2018, immediately preceding another major sell-off.

Here we analyze the Bitcoin hourly data between 2017-11-06 and 2018-01-06.

\begin{figure}
\centering
\begin{minipage}[c]{0.48\textwidth}
    \centering
    \includegraphics[width=\textwidth]{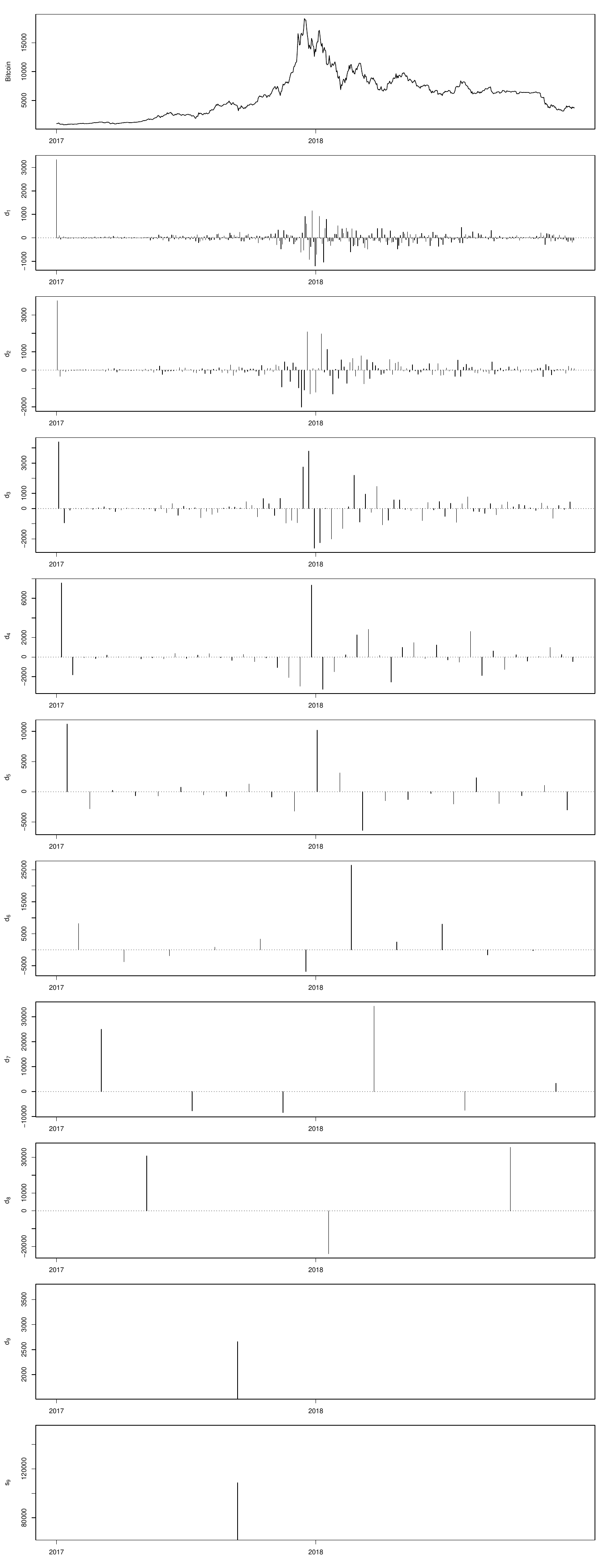}
\end{minipage}
\hfill
\begin{minipage}[c]{0.48\textwidth}
    \centering
    \includegraphics[width=\textwidth]{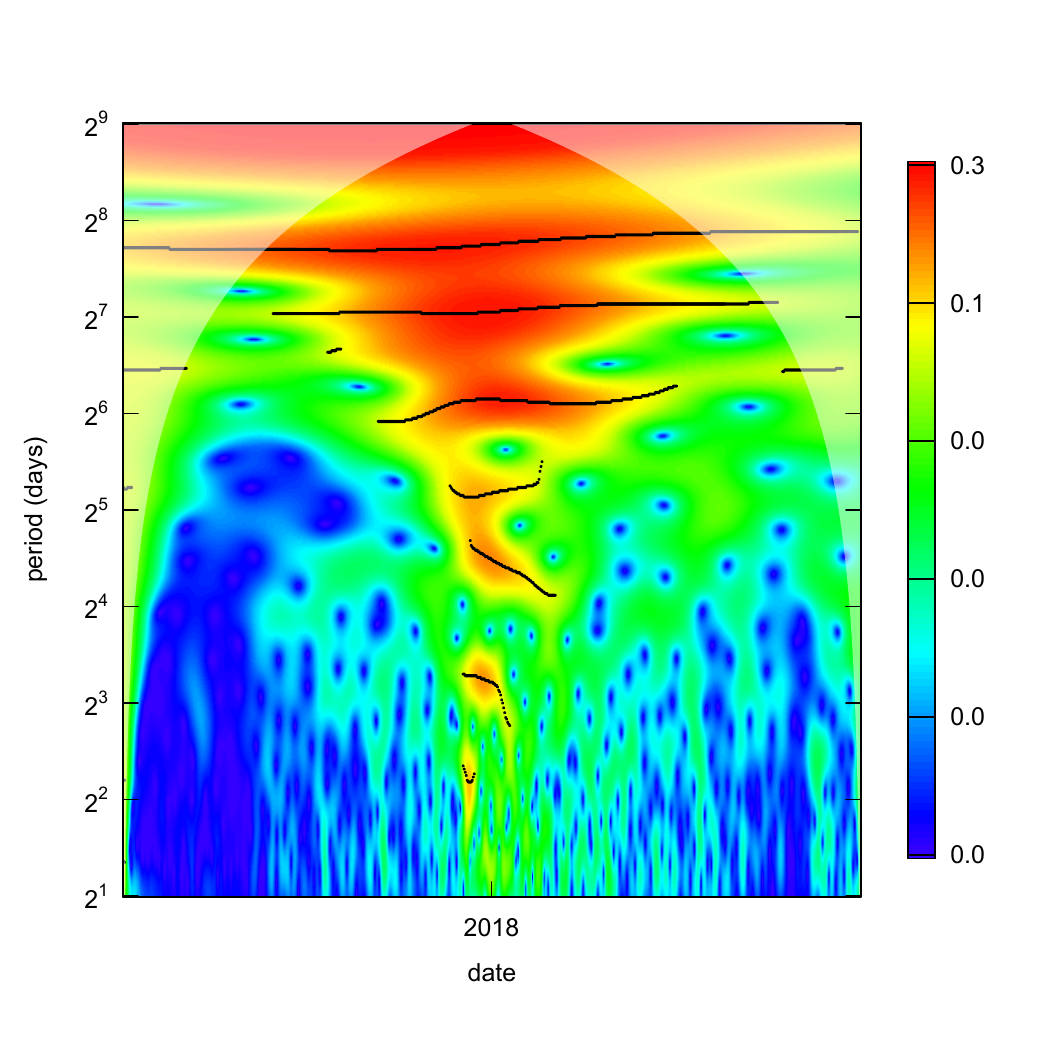}
    \vspace{0.5em}
    \includegraphics[width=0.95\textwidth]{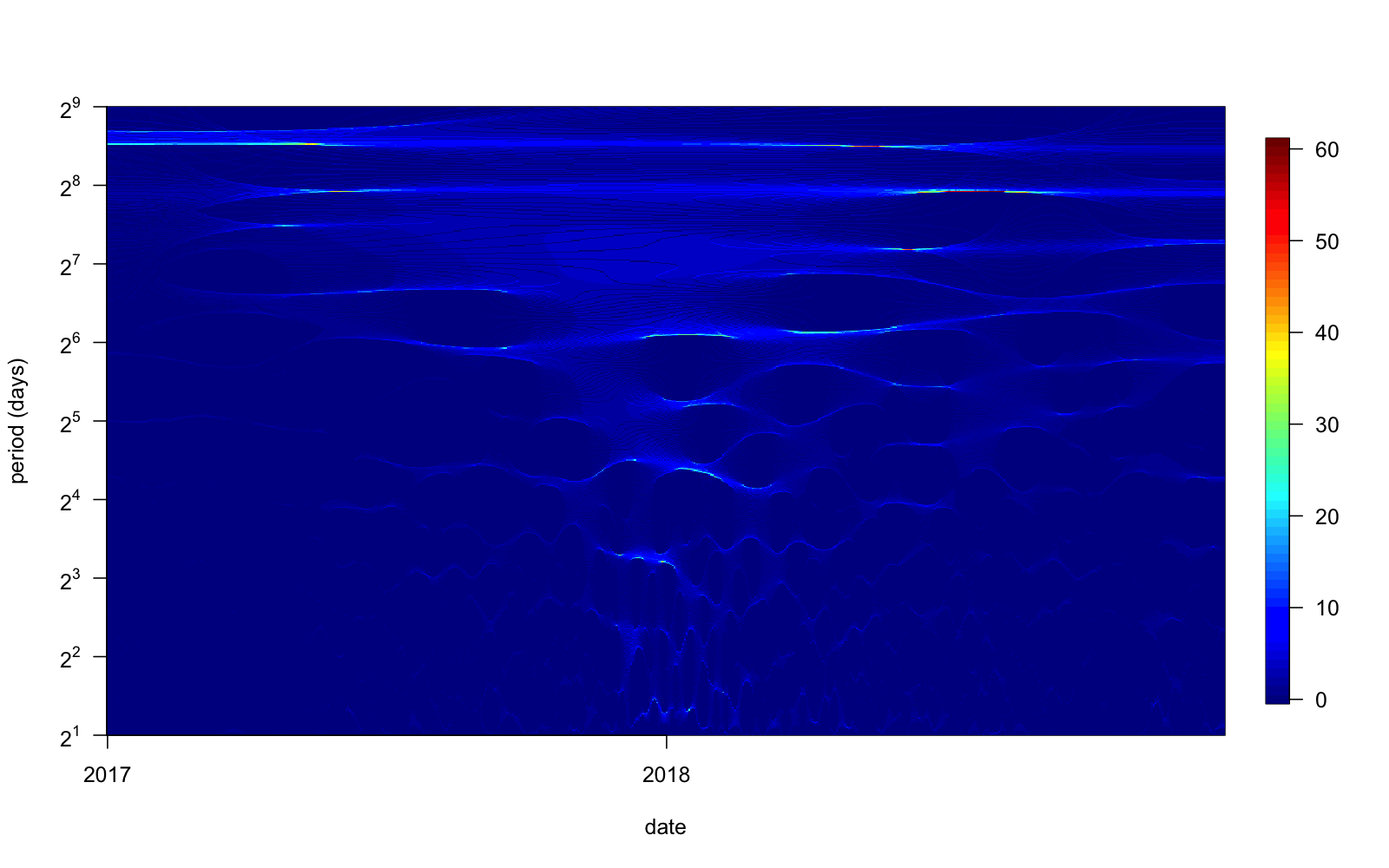}
\end{minipage}
\caption{\textbf{Bitcoin}. \textbf{Left}: Time series and DWT.
\textbf{Top Right}: CWT scaleogram. \textbf{Bottom Right}: SST scaleogram.
{Over the time interval late 2017--beginning 2018, the DWT plots and the CWT and SST scaleograms display increasingly high-frequency (small scale/period) activity, as well as energetic low-frequency (large scale/period) components.}}
\label{fig:Bitcoin_DWT}
\end{figure}


\textbf{Wavelet Analysis.} Fig.\ \ref{fig:Bitcoin_DWT} (Left)  displays the DWT-based analysis of the BTC signal. It shares three traits with the DWT-based analysis of the S\&P500 signal: (a) for multiple individual scales, there seems to be significant heteroskedasticity in the DWT coefficients; (b) {as in the LPPLS model, the small-scale wavelet coefficients become somewhat more energetic throughout the critical period}; (c) {very energetic large-scale modes are present during the critical period.}\\

Figs.\ \ref{fig:Bitcoin_DWT} (Top Right and Bottom Right) depict the CWT-, SST-, and DWT-based analysis of the Bitcoin signal over the time interval 01/01/2017--12/31/2018. In the subinterval of greatest interest (end of 2017-beginning of 2018), both the CWT and SST scaleograms display energy peaks over an expanding range of periods --  around $2^3$, $2^4$, $2^5$, $2^6$, $2^7$, and $2^8$  -- as the series approaches the critical moment. Interestingly, the larger periods stay energetic over most of the time interval. These phenomena can also be observed in the DWT plots.

\begin{figure}
\centering

\begin{minipage}[t]{0.48\textwidth}
    \centering
    \includegraphics[width=\textwidth]{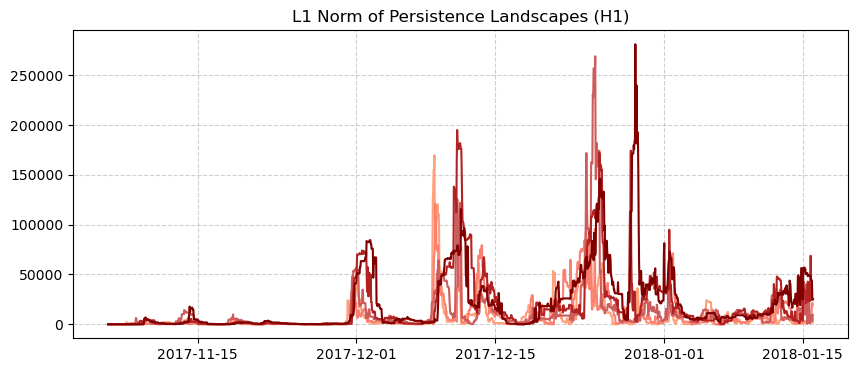}
    \vspace{0.3cm}
    \includegraphics[width=\textwidth]{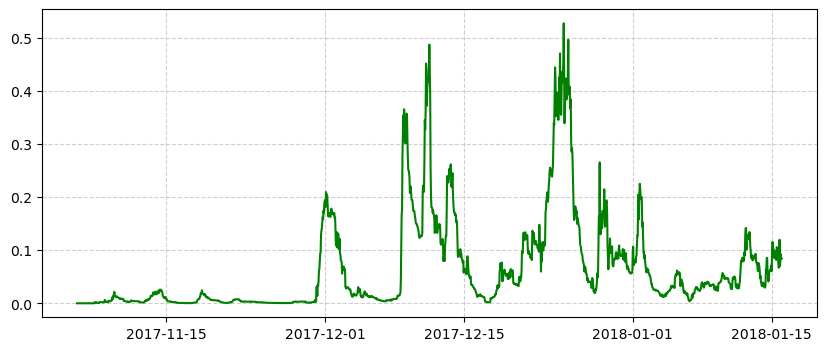}
    \vspace{0.3cm}
    \includegraphics[width=\textwidth]{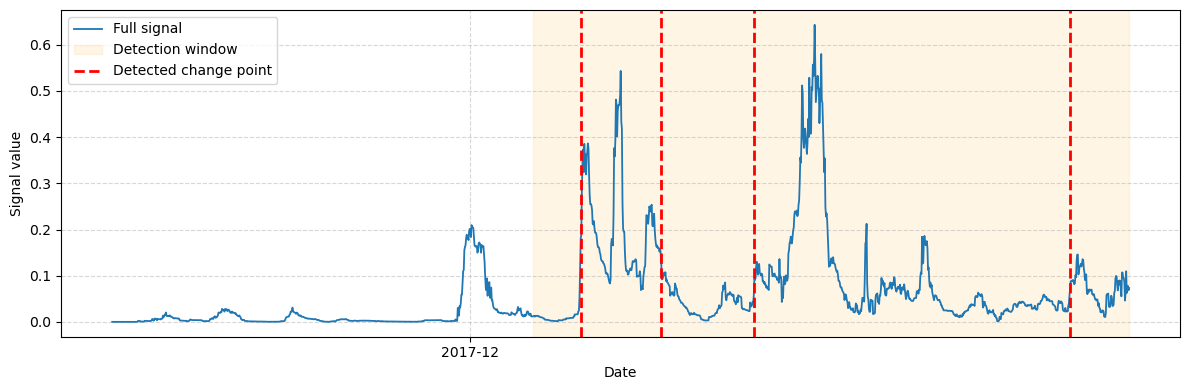}
\end{minipage}
\begin{minipage}[t]{0.48\textwidth}
    \centering
    \includegraphics[width=\textwidth]{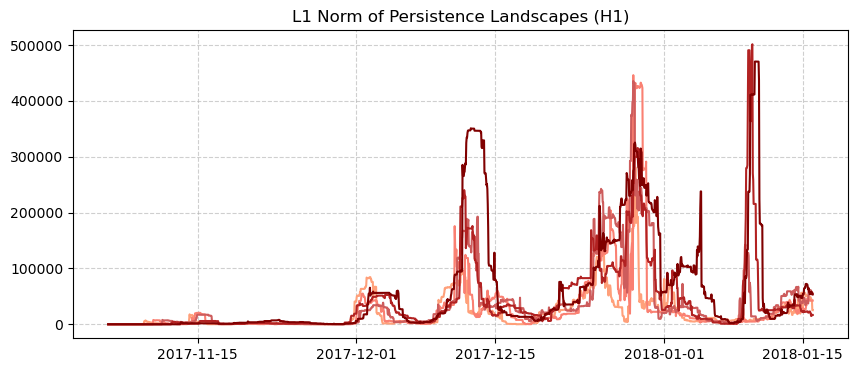}
    \vspace{0.3cm}
    \includegraphics[width=\textwidth]{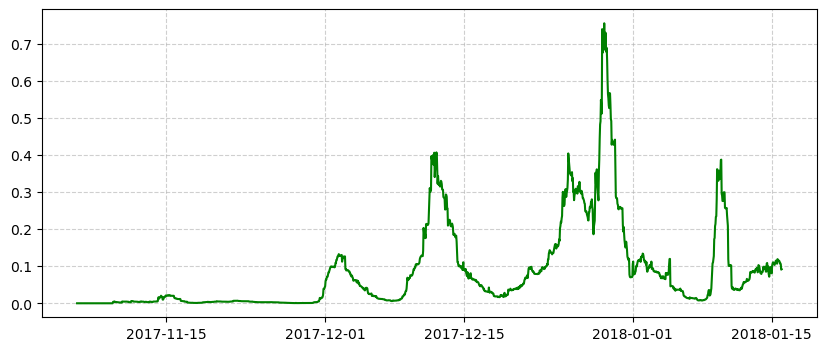}
    \vspace{0.3cm}
    \includegraphics[width=\textwidth]{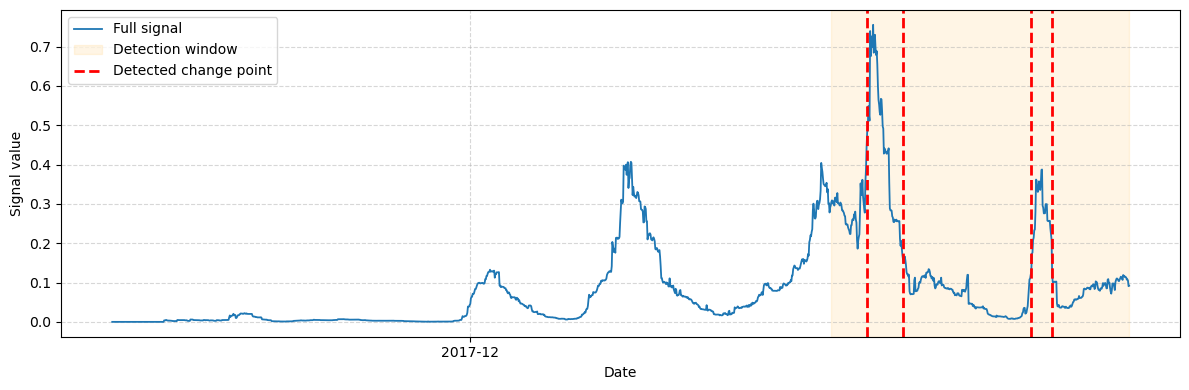}
\end{minipage}
\caption{\textbf{Bitcoin}. \textbf{Left:}   $w=  32, 40, 48, 56, 64$.
\textbf{Right:}  $w= 64, 80, 96, 112, 128$.
\textbf{Top:} The $L^1$-norms of persistence landscapes. The colors go from lighter to darker as the window size increases.
\textbf{Middle:} The average of the normalized $L^1$-time series.
\textbf{Bottom: } CPD applied to the average of the normalized $L^1$-time series. }
\label{fig:TDA_BTC}
\end{figure}

\textbf{TDA Analysis. }
We apply the TDA pipeline to the BTC signal, similarly to Sections \ref{sec:S_LPPLS}, \ref{sec:LPPLS}, and \ref{sec:N_LPPLS}.
Based on the  ranges of characteristic periods, $2^5–2^6$ and $2^6–2^7$, indicated by the wavelet analysis,  we select
the following ranges of sliding window size:
\[w=  32, 40, 48, 56, 64 \textrm { and } 64, 80, 96, 112, 128. \]
See Fig.~\ref{fig:TDA_BTC}.
We note that TDA applied to window sizes \(w=16,20,24,28,32\) yields results similar to those obtained for \(w=32,40,48,56,64\), and we therefore omit the former here.

We observe several spikes in the $L^1$-time series. The most pronounced spikes occur in mid-December, early January, and mid-January, corresponding to the major Bitcoin price movements described at the beginning of this section.
These spikes are associated with the transition from the rapidly growing bubble regime to the highly volatile declining regime that followed the December 2017 peak,  preceding the cryptocurrency market crash.

\section{Conclusions}
In this paper we  refine the Topological Data Analysis (TDA) methodology introduced in \cite{gidea2017topological,gidea2018topological,gidea2020topological,katz2021time} for detecting early warning signals of financial bubbles.
This methodology consists of embedding the given time series of asset prices into a higher-dimensional space, using a sliding window to produce a sequence of point clouds, and applying persistent homology to generate a time series of  $L^1$-norms of persistence landscapes.
Spikes in the time series of the
$L^1$-norms are interpreted as early warning signals of an upcoming financial crash.
Previous work \cite{akingbade2024topological} showed that the  resulting time series of
$L^1$-norms depend strongly on the choice of the TDA parameters, particularly the time-delay used in the embedding and the size of the sliding window.

In this paper, we introduce a procedure, based on the
wavelet transform, for selecting effective values of the sliding window size and the time-delay.
The premise of this procedure is that the financial data prior to the crash exhibits super-exponential growth   superimposed with oscillations increasing in frequency and decreasing in amplitude, consistent with the LPPLS model.
The
wavelet transform maps the original data to the time–frequency domain, allowing us to identify changes in frequency. Based on this time–frequency information, we select sliding-window sizes that allow TDA to capture the  topological features that reflect oscillatory structure of the data.
For each selected sliding-window size, we choose a corresponding time-delay given by formula from \cite{perea2015sliding}.

We illustrate this procedure using several variants of the LPPLS model and real financial data corresponding to the 2008 market crash and the 2018 cryptocurrency market crash.

While in this paper we focus on LPPLS model and financial bubbles, the procedure
that we develop can be used to select parameters for applying TDA to general type signals whose frequencies increase  or decrease  with time (a.k.a. chirp signals).

\section{Acknowledgments}
We are grateful to Yuri Katz for suggesting the approach based on the wavelet transform. 

\FloatBarrier

\bibliographystyle{alpha}
\bibliography{TDA_references.bib}
\end{document}